\documentclass[aps,prb,reprint,superscriptaddress,amsmath,amssymb,floatfix]{revtex4-2}

\usepackage[percent]{overpic}
\usepackage{placeins}
\usepackage{graphicx}
\usepackage{dcolumn}
\usepackage{bm}
\usepackage{braket}
\usepackage[hidelinks]{hyperref}
\newcommand{\ELF}{\mathrm{ELF}}
\newcommand{\IMFP}{\lambda_{\mathrm{inel}}}
\newcommand{\EMFP}{\lambda_{\mathrm{el}}}
\newcommand{\eV}{\,\mathrm{eV}}

\begin{document}

\title{First-principles dielectric response and energetic-electron transport in the Fe–Cr–Nb–Zr high-entropy alloy: The role of configurational disorder
}

\author{Matteo Reggiani}
\affiliation{University of Trento / European Centre for Theoretical Studies in Nuclear Physics and Related Areas (ECT*), Bruno Kessler Foundation, Strada delle Tabarelle 286, 38123 Trento, Italy - CUP F63C26000380001}
\affiliation{Department of Physics and Earth Sciences, University of Ferrara, Via Saragat 1, 44122 Ferrara, Italy}
\affiliation{Trento Institute for Fundamental Physics and Applications (TIFPA-INFN), 38123 Trento, Italy}

\author{Tommaso Morresi}
\affiliation{European Centre for Theoretical Studies in Nuclear Physics and Related Areas (ECT*), Bruno Kessler Foundation, Strada delle Tabarelle 286, 38123 Trento, Italy}
\affiliation{Trento Institute for Fundamental Physics and Applications (TIFPA-INFN), 38123 Trento, Italy}

\author{Maurizio Dapor}
\affiliation{European Centre for Theoretical Studies in Nuclear Physics and Related Areas (ECT*), Bruno Kessler Foundation, Strada delle Tabarelle 286, 38123 Trento, Italy}
\affiliation{Trento Institute for Fundamental Physics and Applications (TIFPA-INFN), 38123 Trento, Italy}

\author{Diego Bisero}
\affiliation{Department of Physics and Earth Sciences, University of Ferrara, Via Saragat 1, 44122 Ferrara, Italy}

\author{Simone Taioli}
\email{taioli@ectstar.eu}
\affiliation{European Centre for Theoretical Studies in Nuclear Physics and Related Areas (ECT*), Bruno Kessler Foundation, Strada delle Tabarelle 286, 38123 Trento, Italy}
\affiliation{Trento Institute for Fundamental Physics and Applications (TIFPA-INFN), 38123 Trento, Italy}

\date{\today}

\begin{abstract}
We present a first-principles workflow for energetic-electron transport in high-entropy alloys (HEAs) and apply it to equiatomic Fe–Cr–Nb–Zr, modelled as a body-centred cubic solid solution. Chemical disorder is represented by eight relaxed 16-atom configurations derived from a reference special quasirandom structure. Elastic scattering is determined from Dirac partial-wave calculations with muffin-tin radii generalised to multicomponent alloys. The energy-loss function (ELF) is computed from first principles and supplemented with atomic data for core excitations. The ELF is dominated by a bulk plasmon at $20.8 \pm 0.7 \eV$, whose peak height varies by up to 25\% of its maximum value across configurations. At odds, the integrated optical spectral weight has a relative standard deviation of only 1.1\%. The inelastic mean free path (IMFP) is also relatively insensitive to the sampled disorder (relative standard deviation $\approx 3\%$), with a minimum of 4.4~\AA\ near 100~eV, and is 15--16\% shorter than the Tanuma--Powell--Penn modified
formula (TPP-2M) prediction between 1 and 10~keV,
well beyond the disorder-induced spread. 
For one representative configuration, spin polarisation and the estimated spin--orbit correction have only a minor effect on the optical ELF. The (001) work function $\chi$, computed for each configuration, is $3.94 \pm 0.13 \,\text{eV}$ and is likewise insensitive to spin polarisation. Monte Carlo simulations for primary energies of
100--7000~eV predict a maximum secondary-electron
yield of 1.2 at normal incidence near 250~eV for an inner potential
$U_0=\chi+\Delta_{\mathrm F}$, where the effective
energy offset $\Delta_{\mathrm F}=6.59~\mathrm{eV}$
is determined from the calculated valence density of states. Using
$U_0=\chi$ increases the maximum yield to 1.9. The backscattering coefficient reaches 0.33 and differs by at most 5\% between the two prescriptions above 250~eV. For energy losses below \(100~\mathrm{eV}\), secondary-electron generation is described by a binding-energy-resolved excitation probability obtained from first-principles transition matrix elements, rather than from a mean binding energy. 
For $U_0=\chi+\Delta_{\mathrm F}$, the reflected secondary-electron yield changes by less than $5\%$ when the work function and the optical ELF are varied separately by one standard deviation in Monte Carlo sensitivity tests. At high primary energies, the angular dependence of the secondary-electron yield approaches the secant law.
As no parameters are fitted to experimental electron yields, the predicted yields and bulk contributions to reflection electron energy-loss spectra provide quantitative benchmarks for future measurements on this alloy.
\end{abstract}
\maketitle

%% ======================================================================
\section{Introduction}
\label{sec:intro}
%% ======================================================================

High-entropy alloys (HEAs) \cite{Yeh2004,yeh_heas, Cantor2004,CANTOR2021100754} depart from the traditional paradigm of a single principal element with only minor additions of other elements. They contain four or more elements in near-equiatomic proportions, providing access to a vast compositional space in which combinations of strength and ductility, high-temperature stability, corrosion and oxidation resistance, and unusual magnetic and catalytic behaviour have been reported \cite{George2019,Miracle2017,Senkov2010}. Despite the strong chemical disorder, many HEAs crystallise on simple
lattices such as body-centred cubic (bcc)~\cite{Senkov2010},
face-centred cubic (fcc)~\cite{Cantor2004}, or hexagonal close-packed
(hcp)~\cite{Feuerbacher2015}, where numerous distinct atomic arrangements
are compatible with the same average composition.  The properties of a given HEA are therefore determined not only by its nominal composition but also by its local chemical environment, and capturing this configurational complexity is a central challenge for theory.\\
\indent
Zr-based alloys are of particular interest for harsh environments. Zr combines a low thermal neutron capture cross section ($\approx 0.18$~b~\cite{ngatlas2}) with excellent corrosion resistance at elevated temperatures, which has made Zr alloys the standard fuel cladding materials in nuclear reactors~\cite{Motta2015}, and makes Zr-containing HEAs attractive candidates for next-generation nuclear and space applications~\cite{Pickering2021}. In this work, we consider the equiatomic Fe–Cr–Nb–Zr alloy, in which Cr is expected to enhance corrosion resistance~\cite{Cr_corrosion}, Fe and Nb provide a robust mechanical matrix~\cite{JIANG2017712}, and competition between the ferromagnetic and antiferromagnetic tendencies of Fe and Cr may lead to tunable magnetic behaviour~\cite{Perumal2022}.\\
\indent
In radiation-rich environments, materials are continuously
exposed to energetic charged particles, such as ions,
positrons, and electrons. Collective and single-particle electronic excitations caused by the impact of a charged beam on a medium, together with the generation and transport of secondary electrons, contribute to energy deposition and radiation damage. For incident ions,
these processes accompany nuclear collisions, which can
directly produce atomic displacements and collision
cascades. For electrons, transport also involves elastic
deflection by screened ions, while emission requires
escape through the surface potential barrier. These
energetic-electron transport and emission processes determine the
secondary-electron yield (SEY) and the backscattering
coefficient and hence influence surface charging,
a key issue for, e.g., spacecraft components and test
masses of space-borne gravitational-wave
detectors~\cite{Taioli2023LISA}. They also determine
the spectra measured by reflection electron energy-loss
spectroscopy (REELS), widely used to characterise the
electronic structure of surfaces. \\
\indent Monte Carlo (MC) transport simulations can predict these observables, provided that the elastic and inelastic scattering cross sections for different projectiles, the energy distribution of excited and emitted electrons, and the material work function are known~\cite{Dapor2003,taioli2010electron,Dapor2023,Taioli2025,Khan2023,Dapor2022Al,Wiciak2023}. For elemental solids and simple compounds, these inputs can be obtained from experiments or semi-empirical models. For a new compositionally complex alloy, such data are generally unavailable, making first-principles calculations a useful alternative.\\
\indent
A workflow combining first-principles calculations of the dielectric response with MC transport has been validated against measured secondary-electron spectra and yields for metals such as Au~\cite{Taioli2023LISA}, and has also been applied to semiconductors, oxides, and biologically relevant media~\cite{azzolini2017monte,Pedrielli2021,deVera2022ijms,deVera2022jpcs,Taioli2023LISA,Taioli2025,Azzolini2020}. First-principles calculations of the inelastic mean free path (IMFP) have also been combined with Monte Carlo simulations of secondary-electron yields in binary Cu–Ni, Cu–Zn, and Mo–Li alloys~\cite{Gutierrez2021}. Here, we extend this approach to HEAs. This requires us to address several challenges that arise in chemically disordered multicomponent materials when constructing transport inputs, including: i) the dielectric response function encoded in the line shape of the energy-loss function (ELF); ii) the electron binding energy distribution in a solid; iii) the muffin-tin radii for elastic electron scattering; iv) the material work function (WF) for secondary electron emission; and v) assessing the sensitivity of the predicted transport observables to the local atomic arrangement. \\
\indent To this end, we sample local chemical environments using a special quasirandom structure (SQS)~\cite{PhysRevLett.65.353,PhysRevB.42.9622} as a reference configuration and probe disorder through composition-preserving atomic rearrangements.
Across the sampled configurations, chemical disorder substantially modifies the plasmon line shape but has little effect on the low-order spectral moments of the optical ELF. The IMFP, which depends on the finite-momentum ELF integrated over the kinematically accessible energy and momentum transfers, also varies relatively little. Separate MC sensitivity tests show that the reflected SEY changes by less than $5\%$ under the optical ELF and work-function perturbations considered here.
We emphasise that the transport inputs are determined independently
of measured electron yields.
\\
\indent
To the best of our knowledge, this is the first application of an ab initio dielectric-response-based energetic-electron transport workflow to equiatomic bcc Fe--Cr--Nb--Zr. 
The inelastic transport inputs are derived from the first-principles ELF of a chemically disordered multicomponent alloy, extended to include core excitations and finite momentum transfer. Furthermore, configurational disorder is explicitly propagated through the workflow by computing the ELF, the IMFP, and the WF for an ensemble of eight SQS-derived configurations, and by assessing the resulting sensitivity of the electron yields through targeted MC simulations. 
In addition, secondary-electron generation is described
by a binding-energy-resolved procedure. For energy
losses below $100~\mathrm{eV}$, the excitation
distribution $H(B|W)$ is obtained from first-principles
transition matrix elements, without assigning a single
mean binding energy. The Rutherford-like $1/B^2$
weighting used in some mean-binding-energy
prescriptions~\cite{deVera2013,deVera2021}
is singular at $B=0$ and requires regularisation
when applied to a metal with a nonzero density
of states at the Fermi level.
Moreover, the partitioning of muffin-tin radii, usually defined for elemental solids and binary compounds, is generalised to multicomponent alloys by averaging over the chemical environment of each species. First-principles WFs are computed for each configuration and used to construct two effective surface-barrier prescriptions, without using experimental WFs for the constituents. Finally, we assess the effects of spin polarisation and spin--orbit coupling on the optical ELF for one configuration.\\
\indent The paper is organised as follows. Section~\ref{sec:methods} describes the structural model of the HEA and the computational methods used in our simulations. Section~\ref{sec:results} presents the results for elastic and inelastic scattering, excitation probabilities, work function, and MC transmitted and backscattered electron yields. 
Section~\ref{sec:approximations} discusses the main approximations involved in our treatment of the ELF, IMFP, and MC simulation.
Section~\ref{sec:conclusions} summarises our conclusions. Technical details and convergence tests are provided in the appendices.

%% ======================================================================
\section{Model and methods}
\label{sec:methods}
%% ======================================================================

\subsection{Structural model of the disordered alloy}
\label{sec:sqs}

Establishing the thermodynamic stability of the disordered bcc phase of Fe–Cr–Nb–Zr requires comparing its free energy with those of competing phases and phase mixtures. For instance, in bcc Nb–Mo–Ta–W, first-principles simulations have shown that atomic relaxations lower the energy of the chemically disordered structure more than that of the ordered structure, thereby reducing the predicted order–disorder transition temperature~\cite{KoermannSluiter2016}.
Here, we model Fe–Cr–Nb–Zr as a substitutional solid solution on a bcc lattice. The choice of the bcc structure is physically motivated: Fe, Cr and Nb are bcc in their ground state, Zr adopts the bcc structure in its high-temperature $\beta$ phase, and the average valence electron concentration of 5.75 electrons per atom lies within the range empirically associated with bcc rather than fcc HEAs~\cite{Guo2011VEC}. Moreover, the atomic size mismatch of the alloy constituents was quantified using a dimensionless parameter
\begin{equation}
\delta =
\left[
\sum_i c_i
\left(
1-\frac{r_i}{\bar r}
\right)^2
\right]^{1/2},
\end{equation}
where \(c_i\) is the atomic concentration of species \(i\), \(r_i\) is its metallic radius (defined as half of the nearest-neighbour distance in its elemental metallic crystal), and
$\bar r = \sum_i c_i r_i$
is the concentration-weighted average metallic radius of the alloy. Therefore, the parameter $\delta$ measures the relative root mean square deviation of the constituent atomic sizes from their mean value. For equiatomic Fe–Cr–Nb–Zr, we obtain $\delta \approx 11\%$. This value is well above the empirical threshold of $\delta \lesssim 6.6\%$, commonly associated with the formation of single-phase random solid solutions~\cite{Zhang2008}, suggesting that significant local lattice distortions and the formation of competing ordered or intermetallic phases may be favoured. In addition, the Zr–Fe and Zr–Cr pairs have strongly negative mixing enthalpies~\cite{Takeuchi2005}. Both factors favour the formation of Laves-type intermetallics, such as ZrFe$_2$, ZrCr$_2$ and NbFe$_2$. The bcc solid-solution model may therefore also be considered relevant to metastable states that can be kinetically stabilised, for example by rapid quenching or thin-film deposition~\cite{RuizYi2016,An2015,Wu2024}. The bcc solid solution adopted here represents a physically motivated structural model rather than a determination of the equilibrium phase diagram of the alloy. Preliminary simulations performed on larger cells show no tendency towards amorphisation and support a crystalline cubic structure. \\
\indent
To represent chemical disorder, we use the SQS method~\cite{PhysRevLett.65.353,PhysRevB.42.9622}. In the cluster expansion formalism~\cite{SANCHEZ1984334}, a configuration \(\sigma\) is characterised by its multisite correlation functions \(\bar\Pi_f(\sigma)\), averaged over all clusters belonging to a symmetry-equivalent figure \(f\). The SQS is a periodic supercell whose short-range correlation functions approximate those of the ideal random alloy, $\bar\Pi_f(R)$~\cite{SANCHEZ1984334}. It was generated using the correlation-matching objective implemented in \textsc{mcsqs}~\cite{avdw:mcsqs}, which favours exact agreement with random-alloy correlations over the largest possible short-range domain. Since physical properties dominated by short-range interactions depend mainly on these correlations, the SQS is expected to approximate the corresponding properties of the random alloy.
\begin{figure*}[hbt!]
\centering
\begin{overpic}[width=0.49\linewidth]{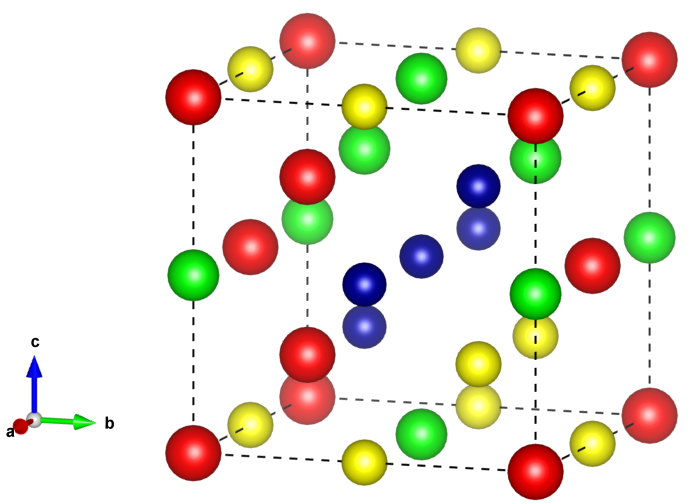}
  \put(8,68){\small\bfseries (a)}
\end{overpic}
\hfill
\begin{overpic}[width=0.49\linewidth]{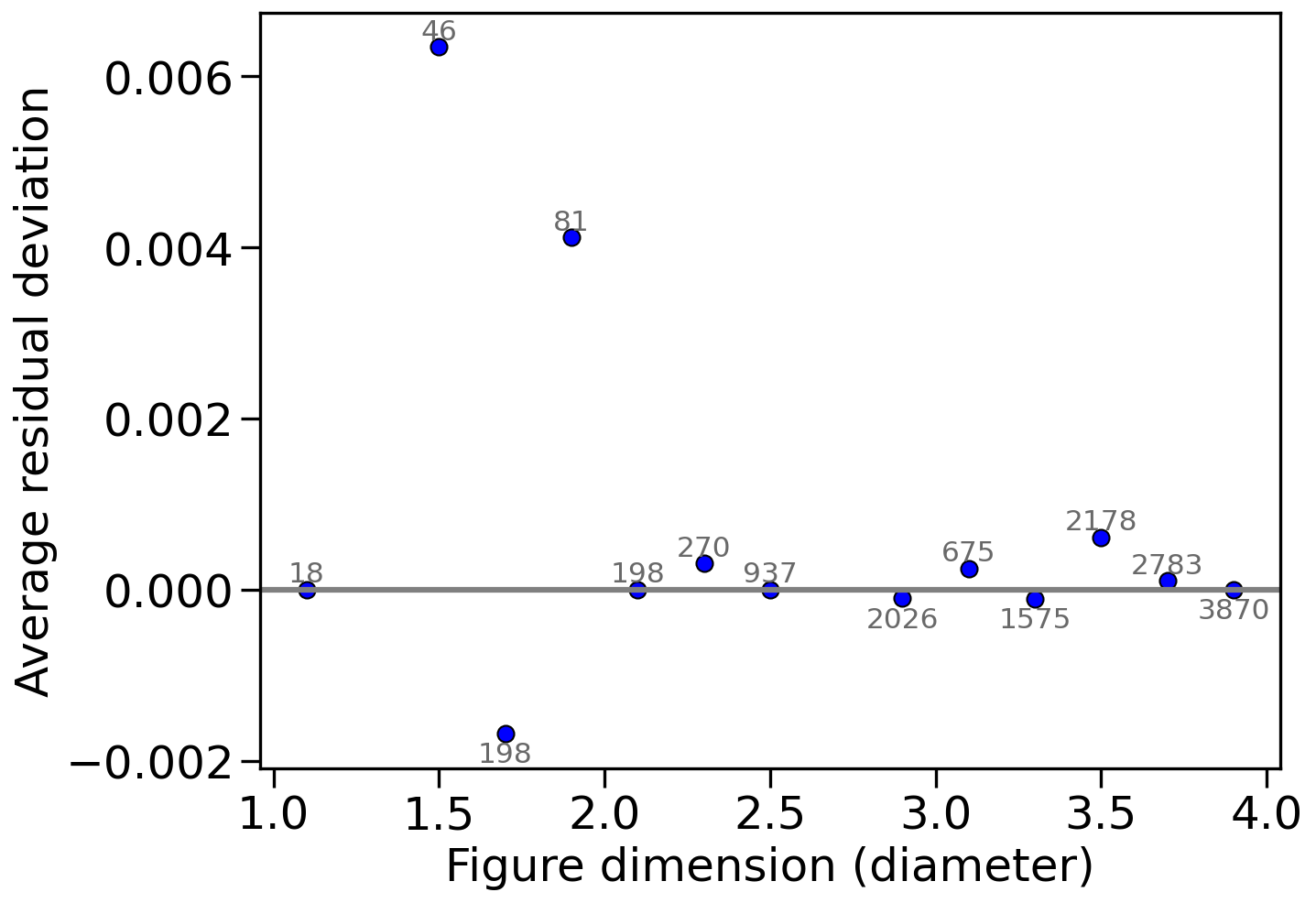}
  \put(8,68){\small\bfseries (b)}
\end{overpic}
\caption{(a) A 16-atom special quasirandom structure
on a $2\times2\times2$ bcc supercell, generated with
\textsc{mcsqs}. Fe, Cr, Nb, and Zr atoms are shown
in red, blue, yellow, and green, respectively.
(b) Mean signed deviation between the SQS and the
random-alloy correlation functions for three-point
figures, as a function of figure diameter
(in units of the bcc lattice constant). The number of symmetry-independent figures is annotated for each data point. }
\label{fig:sqs}
\end{figure*}
We generated a 16-atom SQS, corresponding to a $2\times2\times2$ bcc supercell with equal occupation probabilities for the four species on each site, using the \textsc{mcsqs} code~\cite{avdw:mcsqs} in the Alloy Theoretic Automated Toolkit (ATAT)~\cite{avdw:atat,avdw:atat2}. Pair, triplet and quadruplet figures were included for diameters of up to 6, 4 and 2 bcc lattice constants, respectively, yielding a total of 18,578 clusters. The resulting structure is shown in Fig.~\ref{fig:sqs}(a). Figure~\ref{fig:sqs}(b) shows the mean signed deviation of the three-body correlation functions from the random-alloy targets, grouped by figure diameter. The number of symmetry-independent figures in each group is annotated. Positive and negative residuals can cancel in these averages, which are distinct from the objective used by \textsc{mcsqs} to generate the SQS.
\\
\indent
The SQS serves as the reference configuration for
structural relaxation and for calculating the DOS
and binding energy distributions. We emphasise that
its construction is based on configurational
correlations: atomic species appear only as occupation
labels, without explicit information about chemical
bonding or energetics.\\
\indent
To assess the sensitivity of the calculated transport inputs to the local chemical arrangement, we generated an ensemble of eight 16-atom structures by composition-preserving atomic rearrangements of the reference SQS shown in Fig.~\ref{fig:sqs}(a), obtained using the \textsc{mcsqs} code.
This ensemble of cells is considered to represent different local chemical environments and to estimate the effects of possible configurational variations throughout the macroscopic system.
After structural relaxation (see Sec.~\ref{sec:dft}), the eight configurations span approximately $36~\mathrm{meV}$ in total energy per 16-atom cell. Equally weighted means and standard deviations are used to characterise the sensitivity to the sampled local chemical configurations.

\subsection{Electronic-structure calculations}
\label{sec:dft}

Density functional theory (DFT) calculations were performed using \textsc{Quantum ESPRESSO} (QE)~\cite{Giannozzi_2009,Giannozzi_2017,Giannozzi_2020}. Unless stated otherwise, we used scalar relativistic ultrasoft pseudopotentials (USPPs)~\cite{DalCorso2014} and the PBE generalised-gradient approximation~\cite{PBE1996}. 
USPPs, well suited to plane-wave calculations of transition-metal systems~\cite{Vanderbilt1990},
were used to relax the system geometries, determine
the alloy muffin-tin radii used in elastic-scattering calculations, and calculate the ELF and WF.
The binding-energy distribution used to sample secondary-electron energies was computed with PBE-optimised norm-conserving Vanderbilt pseudopotentials (ONCV-PBE)~\cite{Hamann2013}, as required by our implementation of the transition matrix elements (see Sec.~\ref{sec:HBW}). Projector-augmented-wave (PAW) pseudopotentials with the Perdew–Zunger local-density approximation (LDA)~\cite{PZ1981} were used as an additional cross-check. The plane-wave cutoffs are listed in Table~\ref{tab:dft}. Brillouin-zone integrations for the 16-atom supercell were performed on a $3\times3\times3$ $\mathbf{k}$-point grid, and the ground-state calculations underlying the ELF included 200 bands. Convergence with respect to both parameters is demonstrated in Appendix~\ref{app:convergence}. In the DFT calculations, electronic occupations were treated using the Marzari–Vanderbilt smearing scheme with a smearing parameter of 0.01 Ry (approximately 0.13 eV) and a self-consistency threshold of $10^{-9}$ Ry.
\begin{table}[hbt!]
\caption{Pseudopotentials, plane-wave cut-offs for the wave functions ($E_{\mathrm{wfc}}$) and charge density ($E_{\rho}$), and the equilibrium lattice parameter $a$ of the cubic 16-atom supercell, obtained from the Birch--Murnaghan fit. The corresponding conventional bcc unit-cell lattice parameter, $a_{\mathrm{bcc}}=a/2$, is also reported.}
\label{tab:dft}
\begin{ruledtabular}
\begin{tabular}{lcccc}
Pseudopotential & $E_{\mathrm{wfc}}$ (Ry) & $E_{\rho}$ (Ry) & $a$ ($a_0$) & $a_{\mathrm{bcc}}$ (\AA) \\
\hline
USPP, PBE  & 100 & 600  & 11.88 & 3.14 \\
ONCV, PBE  & 100 & 400  & 11.86 & 3.14 \\
PAW, LDA   & 100 & 1000 & 11.60 & 3.07 \\
\end{tabular}
\end{ruledtabular}
\end{table}

Additionally, for one representative configuration from the eight structures, spin-polarised and spin–orbit calculations (see Sec.~\ref{sec:spin_soc}) were carried out to determine the effect of magnetic polarisation and spin–orbit coupling (SOC) on the ELF of the alloy. For these simulations, we used the PAW-based Vienna Ab initio Simulation Package (VASP) \cite{Kresse1996,Kresse1999}. To isolate the effects of spin polarisation, we used the same relaxed geometry as in the QE calculations, and evaluated both spin treatments at this geometry. The non-spin-polarised and spin-polarised optical ELFs without SOC were calculated on an $8\times8\times8$ $\mathbf{k}$-point grid. We estimated the SOC correction on a $4\times4\times4$ grid and added it to the spin-polarised ELF on the denser grid.
The comparison (reported in Sec.~\ref{sec:spin_soc}) showed only minor differences in the ELF, supporting the non-spin-polarised approximation for the structural model and the energy ranges considered. A further spin-polarised test calculation of the work function is presented in Sec.~\ref{sec:wf}. \\
\indent 
Because constrained relaxations of the cubic cell parameter proved numerically unstable, the equilibrium lattice parameter was determined by fitting the energies of fully relaxed fixed-cell structures, calculated at several lattice parameters, to the third-order Birch–Murnaghan equation of state~\cite{Birch1947} (Appendix~\ref{app:convergence}). The resulting supercell parameters, corresponding to bcc lattice constants of 3.07–3.14~\AA, are given in Table~\ref{tab:dft}. The PBE values agree closely for the two pseudopotential families (ONCV and relativistic USPP) considered here, while the LDA value is smaller by 2\%, consistent with the usual overbinding in LDA. The USPP-PBE value $a = 11.877\,a_0$ ($6.285$~\AA, with $a_0$ the Bohr radius), corresponding to a mass density of $7.81$~g\,cm$^{-3}$ and an atomic density of $0.0645$~\AA$^{-3}$, is used throughout, including in MC calculations. The equation-of-state fit was performed only for the reference SQS. All eight configurations were then internally relaxed at the resulting common lattice parameter.

\subsection{Monte Carlo transport scheme}
\label{sec:mc}

Electron trajectories are simulated using the energy-straggling MC scheme described in Refs.~\cite{Dapor2003,Dapor2023,Taioli2025}. The required inputs are: the elastic and inelastic mean free paths, $\EMFP(E)$ and $\IMFP(E)$; the differential elastic scattering cross section (DESCS), $d\sigma_{\mathrm{el}}/d\Omega$; the differential inverse inelastic mean free path (DIIMFP), $d\IMFP^{-1}/dW$, where $W$ is the energy loss; the excitation weight $H(B|W)$ used to sample the initial binding energy $B$ at a given energy loss $W$ [Eq.~\eqref{eq:cum_B}], with $B$ measured relative to the Fermi level $E_\text{F}$; and the work function $\chi$. \\
\indent The mean free paths, DESCS and DIIMFP are tabulated as functions of the kinetic energy $E$. Along each MC trajectory, we evaluate these quantities at $E=K$, where $K$ denotes the effective kinetic energy of the electron inside the solid. We compare two prescriptions for $K$ and the inner potential $U_0$. With $\mathcal{E}$ denoting the electron energy relative to the Fermi level, the two prescriptions are
\begin{equation*}
(K,U_0)=(\mathcal{E},\chi)
\quad\text{and}\quad
(K,U_0)=(\mathcal{E}+\Delta_{\mathrm F},
         \chi+\Delta_{\mathrm F}).
\end{equation*}
The second (band-referenced) prescription follows
a free-electron-like description, in which the inner
potential is the sum of the work function $\chi$
and the effective internal kinetic energy
$\Delta_{\mathrm F}$ of an electron at the Fermi
level~\cite{ShimizuDing1992,Kieft2008}.
We identify the effective band bottom with the low-energy onset of the calculated valence density of states (DOS), $6.59~\mathrm{eV}$ below the Fermi level (Fig.~\ref{fig:pdos}), and thus set $\Delta_{\mathrm F}=6.59~\mathrm{eV}$. This DOS-based
offset is a modelling choice and need not coincide
with the free-electron Fermi energy inferred from
the valence-electron density. The energy loss $W$
and binding energy $B$ are energy differences and
retain the same definitions in both prescriptions.

Collisions are treated as a Poisson process, so the step length between collisions is sampled from the exponential distribution of free paths, $\Delta s=-\lambda_{\mathrm{tot}}\ln\mu_1$, with $\lambda_{\mathrm{tot}}^{-1}=\EMFP^{-1}+\IMFP^{-1}$ and $\mu_1$ a uniform random number in $(0,1]$ (in general, all subsequent $\mu_i$ are also uniform random numbers in $(0,1]$). 
The collision is elastic if
$\mu_2<\lambda_{\mathrm{tot}}/\lambda_{\mathrm{el}}$,
and inelastic otherwise. For an elastic collision, the polar angle $\theta$ is obtained by inverting the cumulative distribution
\begin{equation}
\mu_3 = \frac{2\pi}{\sigma_{\mathrm{el}}}\int_0^\theta \frac{d\sigma_{\mathrm{el}}}{d\Omega}(\theta')\sin\theta'\,d\theta',
\label{eq:cum_el}
\end{equation}
with the azimuthal angle sampled uniformly in $[0,2\pi)$. For an inelastic collision, \(W\) is obtained from
\begin{equation}
\mu_4 = \IMFP(E) \int_0^W \frac{d\IMFP^{-1}}{dW'}(E,W')\,dW',
\label{eq:cum_inel}
\end{equation}
and the primary electron is deflected according to binary collision kinematics~\cite{Dapor2023}.\\
\indent 
In contrast to standard MC calculations, which typically use a mean binding energy, here we introduce a binding-energy-resolved procedure based on ab initio calculations, which we explain in detail in Sec.~\ref{sec:HBW}. \\
\indent The secondary electron emission angles relative to the incident direction, $\theta_s$ and $\phi_s$, are calculated as functions of the energy loss, $W$. For large energy losses ($W > 50$ eV), they are obtained from classical scattering theory as $\theta_s = -\theta + \pi/2$ and $\phi_s = \phi + \pi$, where $\theta$ and $\phi$ are the deflection angles of the incident electron. 
For energy losses $W \le 50~\mathrm{eV}$, the initial directions of secondary electrons are sampled isotropically. This effective description
is motivated by previous MC comparisons
for solid targets, in which isotropic initial
directions improved agreement with experiment ~\cite{Dapor2009Angles,Taioli2023LISA};
post-collision interactions may cause the gradual loss of the directional preference characteristic of binary encounters at high energy.
The crossover between the two angular distributions is defined by the transferred energy $W$, rather than
by the secondary-electron energy $W-B$ relative to
$E_\text{F}$. Consequently, events with $W>50~\mathrm{eV}$
can also generate low-energy secondary electrons.\\
\indent
For a given $\mathcal{E}$, both prescriptions yield the same kinetic energy in vacuum for a transmitted electron, \(K_{\mathrm{vac}} = K - U_0 = \mathcal{E} - \chi\), but different transmission probabilities and escape cones.
For an electron approaching the surface at a polar
angle $\theta$ relative to the surface normal,
transmission is forbidden when
$K\cos^2\theta\leq U_0$.
Otherwise, the transmission probability is
\begin{equation}
T = \frac{4\sqrt{1-U_0/(K\cos^2\theta)}}
{\left[1+\sqrt{1-U_0/(K\cos^2\theta)}\right]^2}.
\label{eq:T}
\end{equation}
In both prescriptions, the normal-emission
threshold is $\mathcal{E}=\chi$. For the same $\mathcal{E}$ and internal angle, the band-referenced prescription gives a narrower escape cone and a lower transmission probability. Both prescriptions simplify the band dispersion and surface potential. They are used to quantify model sensitivity rather than to establish rigorous bounds on the physical inner potential or the electron yield.\\
\indent
In all simulations, electrons are tracked until they escape or their effective internal kinetic energy falls below $U_0$, equivalently until $\mathcal{E}<\chi$. For each run, we simulated $10^7$ primary electron trajectories in a film of thickness 200~nm, with primary energies $E_0$ between 100 and 7000~eV and incidence angles of $0^\circ$, $30^\circ$ and $60^\circ$ relative to the surface normal. To account for the experimental energy resolution, the beam energy was given a Gaussian spread with a standard deviation of 0.4~eV.\\
\indent
Electrons leaving the upper (lower) surface are classified as reflected (transmitted) electrons. We report the reflected secondary-electron yield $\delta_r$, the backscattering coefficient $\eta_r$, and their transmitted counterparts $\delta_t$ and $\eta_t$, all normalised to the number of primary electrons. Electrons leaving the sample with a kinetic energy in vacuum above 50~eV are classified as primary, and those below this threshold as secondary.\\
\indent 
The dielectric response calculations refer to the three-dimensionally periodic bulk alloy, whereas the Monte Carlo simulations describe a laterally homogeneous film of finite thickness with entrance and exit surfaces. The work function is obtained separately from (001) slab calculations.

\subsection{Elastic scattering}
\label{sec:elastic_methods}

Elastic cross sections were computed with the \textsc{elsepa} code~\cite{Salvat2005,Salvat2021} by solving the Dirac equation for an electron in a central potential and extracting the phase shifts $\delta_l^{\pm}$ of the partial waves with total angular momentum $j = l \pm 1/2$. Given \(\delta_l^{\pm}\), the direct and spin-flip scattering amplitudes are~\cite{Salvat2005}
\begin{align}
f(\theta)&=\frac{1}{2ik_{\mathrm{rel}}}\sum_{l=0}^\infty\Big\{(l+1)\left[e^{2i\delta_l^+}-1\right]\nonumber\\
&\qquad\qquad+l\left[e^{2i\delta_l^-}-1\right]\Big\}P_l(\cos\theta),\\
g(\theta)&=\frac{1}{2ik_{\mathrm{rel}}}\sum_{l=1}^\infty\left[e^{2i\delta_l^-}-e^{2i\delta_l^+}\right]P_l^1(\cos\theta),
\end{align}
where $k_{\mathrm{rel}}$ is the relativistic wave number, and the DESCS for an unpolarised beam is \(d\sigma_{\mathrm{el}}/d\Omega=|f|^2+|g|^2\). The scattering potential includes the nuclear and Hartree electrostatic contributions, the Furness–McCarthy exchange potential~\cite{Furness1973}, and an LDA-based correlation–polarisation correction. Absorption was not included at this stage to avoid double counting, because inelastic channels are treated explicitly in the MC simulations.\\
\indent
Solid-state effects are introduced through the muffin-tin approximation: inside a sphere of radius $r_{\mathrm{mt}}$ the potential is that of the atom in the solid, while outside it is taken to be constant. In an ordered elemental solid, $r_{\mathrm{mt}}$ is usually taken as half the nearest-neighbour distance, and in a binary compound $AB$ with bond length $d$ the sphere radii can be partitioned according to the covalent radii~\cite{Cordero2008}, $r_{\mathrm{mt}}^A=d\,r_{\mathrm{cov}}^A/(r_{\mathrm{cov}}^A+r_{\mathrm{cov}}^B)$. For a random multicomponent alloy with concentrations \(c_j\), we generalise this prescription by averaging over the chemical environment of each species. Denoting by \(d_{ij}\) the nearest-neighbour distance between species \(i\) and \(j\) in the relaxed structure, we define $\bar d_i=\sum_j c_j d_{ij}$ and $\bar r_{\mathrm{cov}}=\sum_j c_j r^j_{\mathrm{cov}}$, and set
\begin{equation}
r_{\mathrm{mt}}^i=\bar d_i\,\frac{r^i_{\mathrm{cov}}}{r^i_{\mathrm{cov}}+\bar r_{\mathrm{cov}}}.
\label{eq:rmt}
\end{equation}
For Fe, where the covalent radii for low-spin and high-spin configurations differ (1.32 and 1.52~\AA, respectively), their arithmetic mean, 1.42~\AA, was adopted as a representative value.
The DESCS of the alloy is the incoherent sum of the atomic contributions,
\begin{equation}
\frac{d\sigma_{\mathrm{el}}}{d\Omega}\bigg|_{\mathrm{tot}}=\sum_i N_i\frac{d\sigma_{\mathrm{el}}}{d\Omega}\bigg|_i,
\qquad
\EMFP^{-1}=\frac{1}{V_{\mathrm{cell}}}\sum_i N_i\,\sigma_{\mathrm{el}}^i,
\label{eq:descs}
\end{equation}
where \(N_i = 4\) is the number of atoms of species \(i\) in the supercell of volume \(V_{\mathrm{cell}}\), and \(\sigma^i_{\mathrm{el}}\) is the total elastic scattering cross section of species \(i\). Coherent multicentre scattering, and the reasons for our decision to retain incoherent elastic scattering, are discussed in Appendix~\ref{app:coherent}.

\subsection{Inelastic scattering}
\label{sec:inelastic_methods}

\subsubsection{Dielectric formalism}

Within Ritchie's dielectric theory~\cite{Ritchie1957},
the inelastic response of the medium is characterised
by the dimensionless energy-loss function
$\mathrm{ELF}(q,W)=\operatorname{Im}[-1/\epsilon(q,W)]$,
where $\epsilon(q,W)$ is the longitudinal dielectric
function, including the conduction-electron response.
Assuming an isotropic response, the differential
probability per unit path length and per unit energy
loss is described by the DIIMFP, which in the
nonrelativistic limit is given by~\cite{Dapor2023},

\begin{align}
\frac{d\IMFP^{-1}}{dW}(E,W)&=\frac{1}{\pi a_0 E}\int_{q_-}^{q_+}\frac{dq}{q}\,\mathrm{Im}\!\left[\frac{-1}{\epsilon(q,W)}\right],
\label{eq:diimfp}\\
\IMFP^{-1}(E)&=\int_0^{W_{\max}}\frac{d\IMFP^{-1}}{dW}(E,W)\,dW,
\label{eq:imfp}
\end{align}
with $\hbar q_\pm=\sqrt{2mE}\pm\sqrt{2m(E-W)}$, where \(m\) is the electron mass. 
In Eqs.~\eqref{eq:diimfp} and \eqref{eq:imfp}, $E$ is the kinetic-energy argument of the tabulated transport functions. We set $W_{\max}=E/2$, following the conventional identification of the more energetic outgoing electron as the primary in the zero-binding-energy, stationary-target binary-collision limit~\cite{Dapor2023}. In the binding-energy-resolved model, the two outgoing energies relative to the Fermi level are $\mathcal{E}-W$ and $W-B$. Their energy ordering gives $W\leq(\mathcal{E}+B)/2$, or $W\leq(K-\Delta_{\mathrm F}+B)/2$ for the band-referenced prescription. The fixed tabulation cutoff $E/2$ is therefore a model approximation and is not the binding-energy-dependent ordering limit in general. As a sensitivity check on the tabulated IMFPs, we also evaluated Eq.~\eqref{eq:imfp} with the larger integration limit $W_{\max}=E$, for comparison with the Penn-algorithm calculations~\cite{TPP2M1994}. The two choices give IMFPs differing by less than $2\%$ above 1~keV, but by about $25\%$ at 100~eV (Sec.~\ref{sec:imfp}); this does not affect the conclusions regarding configurational disorder.
\\
{At fixed $\mathcal{E}$, shifting the energy argument of the transport inputs from $\mathcal{E}$ to $\mathcal{E}+\Delta_{\mathrm F}$ (Sec.~\ref{sec:mc}) changes the IMFP by less than $2\%$ for $\mathcal{E}>100~\mathrm{eV}$, but shortens it by $5\%$ at $\mathcal{E}=50~\mathrm{eV}$ and by about $40\%$ at $\mathcal{E}=10~\mathrm{eV}$, because the higher energy argument lies closer to the IMFP minimum. The EMFP changes by at most $6\%$ for $\mathcal{E}>50~\mathrm{eV}$, and by up to about $30\%$ at $\mathcal{E}=15$--$20~\mathrm{eV}$.}
\\
\indent The ELF, of course, contains information on both collective (plasmon) and single-particle valence and core excitations. Phonon and other quasi-elastic channels are neglected. Evaluating Eqs.~\eqref{eq:diimfp} and \eqref{eq:imfp} requires the ELF over the whole Bethe surface, i.e. the $(q,W)$ domain. We construct this in three steps, following the strategy of Refs.~\cite{Pedrielli2021,deVera2022ijms,deVera2013}.

\subsubsection{Ab initio optical ELF}

The ELF for energy losses $W < 100 \text{ eV}$ was computed for each HEA configuration using the \textsc{turboEELS} routine in QE~\cite{Timrov2013,Timrov2015}, except for the spin-polarised and spin–orbit calculations, which were performed using VASP. TurboEELS solves the linearised time-dependent density functional perturbation theory (TDDFPT) equations for the charge density susceptibility using the Liouville–Lanczos method. This approach avoids the explicit calculation of empty states and includes crystal local-field effects. We used 4000 Lanczos iterations, extrapolated to 20 000 with the bi-constant scheme, and a broadening of 0.02 Ry. We note that the optical limit, dictated by the \textsc{turboEELS} code requirements, was approximated using a finite momentum transfer of $q =1.7\times10^{-4}~\text{\AA}^{-1}$ along the [111] direction.

\subsubsection{Extension to core excitations}
\label{sec:nist_extension}
The frozen core states are not included explicitly in the pseudopotential calculations; however, they contribute to the ELF at large \(W\) and must be included in our model to obtain the IMFP. Since inner-shell excitations are only weakly affected by the chemical environment, we described them using the atomic X-ray form factors $f_1 + i f_2$ tabulated by NIST~\cite{nist_xray_form_factor,Chantler2000}. The refractive index \(\nu\) and the extinction coefficient \(\kappa\) of the alloy are given by
\begin{equation}
\nu = 1 - \frac{r_e (hc)^2}{2\pi V_{\mathrm{cell}} W^2} \sum_i f_{1,i}, \quad
\kappa = \frac{r_e (hc)^2}{2\pi V_{\mathrm{cell}} W^2} \sum_i f_{2,i},
\end{equation}
where \(r_e = e^2/(4\pi\varepsilon_0 m c^2)\) is the classical electron radius, \(e\) is the elementary charge, \(\varepsilon_0\) is the vacuum permittivity, \(m\) is the electron mass, \(c\) is the speed of light, \(V_{\mathrm{cell}}\) is the volume of the calculation supercell, and the sums run over all atoms in the cell. The optical ELF in the energy range of interest can be calculated as \(\mathrm{ELF}_{\mathrm{NIST}} = 2 \nu \kappa / (\nu^2 + \kappa^2)^2\). The ab initio and NIST ELFs were joined using a sigmoid switching function \(S(W) = \{1 + \exp[-(W - W_0)/\Delta]\}^{-1}\), with \(W_0 = 85\,\mathrm{eV}\) and \(\Delta = 5\,\mathrm{eV}\), giving \(\mathrm{ELF} = (1 - S)\,\mathrm{ELF}_{\mathrm{DFT}} + S\,\mathrm{ELF}_{\mathrm{NIST}}\) in the window \(70 < W < 100\,\mathrm{eV}\), and the ab initio (NIST) ELF below (above) this window. The window was chosen to be as wide as possible while excluding all peaks in the ab initio ELF spectrum.\\
\indent 
The quality of the optical ELF extended with the NIST data was assessed using the \(f\)-sum and perfect-screening (\(ps\)) sum rules:
\begin{align}
Z_{\mathrm{eff}}(W)&=\frac{V_{\mathrm{cell}}}{2\pi^2 r_e(\hbar c)^2}\int_0^W W'\,\ELF(0,W')\,dW' \nonumber\\ &\qquad\xrightarrow[\text{W$\rightarrow\infty$}]{} Z_{\mathrm{tot}},\\\vspace{5mm}
P(W)&=\frac{2}{\pi}\int_0^W\frac{\ELF(0,W')}{W'}\,dW'\xrightarrow[\text{W$\rightarrow\infty$}]{} 1,
\end{align}
where \(Z_{\mathrm{tot}} = 524\) is the total number of electrons in the supercell, and \(P \to 1\) for conductors.
\begin{table*}[tbp!]
\caption{Parameters of the Drude–Lorentz fit
of the ELF for the representative Fe–Cr–Nb–Zr
SQS. The optical parameters $W_i(0)$,
$\gamma_i(0)$, and $A_i$ enter Eq.~\eqref{eq:drude},
while $a_i$, $b_i$, and $c_i$ describe the
momentum-transfer dependence through
Eq.~\eqref{eq:dispersion} (with the units used for the coefficients, the momentum transfer $q$ is expressed in \AA$^{-1}$). The fit was constrained to $0 \le a_i, b_i, c_i \le 100$ (in the units given) and, for the 12 oscillators
describing the ab initio range, $W_i(0) \le 100$~eV. The lower bounds ensure that oscillator energies and
widths do not decrease with $q$, keeping Eq.~\eqref{eq:dispersion} physical when extrapolated beyond $q = 2$~\AA$^{-1}$. Coefficients at the upper bound belong mainly to semi-core and
high-energy oscillators, whose spectral weight shifts to higher energy losses with increasing $q$; the
bound prevents unconstrained growth of these terms in the extrapolated region (see Sec.~\ref{sec:extension}). For oscillators $13$--$16$, the zero dispersion and broadening coefficients (indicated by a dash) correspond to momentum-independent optical core contributions.}
\label{tab:elf_fit}
\begin{ruledtabular}
\begin{tabular}{rcccccc}
$i$ & $W_i(0)$ & $\gamma_i(0)$ & $A_i$
    & $a_i$ & $b_i$ & $c_i$ \\
    & (eV) & (eV) & (eV$^2$)
    & (eV$^2$\,\AA$^2$)
    & (eV$^2$\,\AA$^4$)
    & (eV\,\AA$^2$) \\
\hline
1  & 10.34 & 2.012 & 4.527 & 0.000 & 0.000 & 2.053\\
2  & 13.64 & 3.496 & 9.658 & 0.000 & 4.768 & 10.73\\
3  & 20.97 & 8.263 & 252.5 & 60.80 & 1.399 & 4.104\\
4  & 34.74 & 8.176 & 98.35 & 93.50 & 0.000 & 0.000\\
5  & 38.69 & 3.343 & 41.75 & 100.0 & 16.22 & 1.101\\
6  & 44.31 & 12.26 & 229.0 & 100.0 & 59.72 & 0.983\\
7  & 50.96 & 3.616 & 35.87 & 0.000 & 0.000 & 1.465\\
8  & 54.68 & 8.500 & 63.47 & 100.0 & 100.0 & 0.837\\
9  & 59.09 & 4.377 & 34.06 & 0.00 & 1.329 & 0.011\\
10 & 62.70 & 10.47 & 78.22 & 100.0 & 100.0 & 28.89\\
11 & 71.24 & 20.68 & 87.60 & 44.25 & 18.44 & 0.475\\
12 & 100.0 & 54.55 & 55.19 & 100.0 & 100.0 & 100.0\\
13 & 363.9 & 500.0 & 1422 & - & - & -\\
14 & 2861 & 997.3 & 194.3 & - & - & -\\
15 & 20.28$\times10^3$ & 2180 & 20.23 & - & - & -\\
16 & 28.71$\times10^3$ & 3969 & 11.07 & - & - & -
\end{tabular}
\end{ruledtabular}
\end{table*}

\subsubsection{Extension to finite momentum transfer}
\label{sec:extension}

Calculating the ELF on a dense $q$ grid with TDDFPT is prohibitively expensive for a 16-atom disordered cell. TDDFPT ELFs were therefore computed only for momentum transfers $q=0.17$, 0.43, 0.87, 1.30, 1.73, 2.60, and 3.46~\AA$^{-1}$ along the [111] direction, and were used to fit and check the $q$ dependence of a parametrisation inspired by the Mermin ELF--generalised oscillator strength (MELF-GOS) approach~\cite{Abril1998,HerediaAvalos2005}. The optical ELF across the entire energy range for each HEA configuration was fitted using a sum of \(N = 16\) Drude–Lorentz oscillators (12 at or below and 4 above \(100\, \text{eV}\)).
\begin{equation}
\ELF(q,W) = \sum_{i=1}^{N} \frac{A_i \, \gamma_i(q) \, W}{\left[ W^2 - W_i(q)^2 \right]^2 + \left[ \gamma_i(q) W \right]^2}.
\label{eq:drude}
\end{equation}
The dispersion of each oscillator was parametrised as
\begin{equation}
\begin{gathered}
A_i(q)=A_i(0),\qquad \gamma_i(q)=\gamma_i(0)+c_iq^2,\\
W_i(q)^2=W_i(0)^2+a_iq^2+b_iq^4.
\end{gathered}
\label{eq:dispersion}
\end{equation}
This form is modelled on the dispersion of the bulk plasmon of a
free-electron gas, which interpolates between the long-wavelength result
of the random-phase approximation,
$(\hbar\omega_q)^2\simeq(\hbar\omega_{\rm p})^2+\tfrac{3}{5}(\hbar v_{\rm F}q)^2$,
where the quadratic term arises from the Fermi motion of the electrons,
and the free-particle limit $\hbar\omega_q\to\hbar^2q^2/2m$ at large
$q$~\cite{PinesNozieres1966}. The extension of an oscillator
representation of the optical ELF to finite momentum transfer goes back to
Ritchie and Howie~\cite{RitchieHowie1977}. Keeping $A_i$ independent of
$q$ preserves the energy-weighted integral of the fitted ELF, since
$\int_0^\infty W\,\ELF(q,W)\,dW=(\pi/2)\sum_i A_i$; the absolute $f$-sum
values before and after fitting are discussed in Sec.~\ref{sec:elf}.\\
\indent 
The coefficients $a_i$, $b_i$, and $c_i$ were treated as free parameters and fitted to the TDDFPT spectra computed along [111] for $q<2$~\AA$^{-1}$; at larger $q$ the ELF becomes too featureless to resolve individual oscillators [Fig.~\ref{fig:elf_q}(a)]. Figure~\ref{fig:elf_q}(b) shows that Eq.~\eqref{eq:dispersion} reproduces the calculated dispersion and broadening of the plasmon. Since the disordered alloy is macroscopically cubic, its response is isotropic in the optical limit; at finite $q$, we neglect any orientational dependence and apply the [111] dispersion to all directions. For
$q>2$~\AA$^{-1}$, the ELF entering the IMFP integral,
Eq.~\eqref{eq:imfp}, was obtained by extrapolating
Eq.~\eqref{eq:dispersion} with the same coefficients. Because these are
not fixed to their free-electron values, the extrapolation is
phenomenological and is not constrained to reproduce the Bethe ridge. The
TDDFPT spectra at $q=2.60$ and $3.46$~\AA$^{-1}$ were used as a
qualitative check of the extrapolated response, although individual
oscillators could not be resolved reliably at these momentum transfers. The values of the fitted coefficients for the optical and finite-\(q\) ELF are given in Table~\ref{tab:elf_fit}. For the four core-excitation oscillators
($i=13$--$16$), the energies and widths were
kept independent of momentum transfer,
$W_i(q)=W_i(0)$ and
$\gamma_i(q)=\gamma_i(0)$.
Accordingly, $a_i=b_i=c_i=0$ for these oscillators.\\

\subsubsection{Modelling of disorder}
\label{sec:disorder}
Finally, to quantify the effects of disorder, we computed the ensemble-averaged ELF and its standard deviation for each of the calculated momentum transfers $q=1.7\times10^{-4}$, 0.17, 0.43, 0.87, 1.30, 1.73, 2.60, and 3.46~\AA$^{-1}$ along the [111] direction,
\begin{align}
\overline{\ELF}(q,W)&=\frac{1}{N_c}\sum_{c=1}^{N_c}\ELF_c(q,W),\\
\sigma^2_{\ELF}(q,W)&=\frac{1}{N_c}\sum_{c=1}^{N_c}\left[\ELF_c(q,W)-\overline{\ELF}(q,W)\right]^2,
\end{align}
where $N_c=8$ is the number of configurations
considered. The procedures described in
Secs.~\ref{sec:nist_extension} and
\ref{sec:extension} were applied to each
configuration and to the ensemble-averaged ELF.
For the sensitivity analysis, we constructed
the following pointwise envelopes in the
optical limit:
\begin{equation}
\ELF_{\pm}^{\mathrm{opt}}(W)
=\overline{\ELF}(0,W)
\pm\sigma_{\ELF}(0,W).
\end{equation}
Each envelope was independently fitted using
the Drude--Lorentz representation and extended
to finite momentum transfer according to
Eqs.~\eqref{eq:drude} and \eqref{eq:dispersion}.
The resulting energy-loss functions are
denoted by $\ELF_{\pm}^{\mathrm{sens}}(q,W)$.
The IMFP and DIIMFP calculated from the
ensemble-averaged ELF serve as the reference
for the sensitivity tests, whereas those
obtained from $\ELF_{\pm}^{\mathrm{sens}}(q,W)$
are used to assess the influence of
configurational disorder on electron transport.

\subsection{Excitation probability and binding-energy distribution}
\label{sec:HBW}

The effective kinetic energy assigned to a secondary electron depends on the initial-state binding energy $B$. For an occupied state with energy $\varepsilon$ measured relative to the Fermi level, $B=-\varepsilon$.
Here, binding energy denotes the depth below the Fermi level and applies to both delocalised valence states and core states; it is distinct from the work function $\chi$, which is the energy difference between the vacuum and Fermi levels.
An energy transfer $W$ therefore places the excited
electron at an energy $W-B$ above $E_\mathrm{F}$.
A common approximation uses a mean binding energy, obtained either by weighting the occupied density of states (DOS)~\cite{Dapor2023}, or by including a Rutherford-like $1/B^2$ transition weighting~\cite{deVera2013,deVera2021}. The latter was developed for molecular systems and becomes ill-defined in metals, where the occupied states extend continuously up to \(B = 0\). Here we instead sample \(B\) using the following first-principles excitation weight
\begin{multline}
H(B|W,\mathbf{q})=\sum_{\substack{n\in\mathrm{occ}\\ m\in\mathrm{unocc}}}\sum_{\mathbf{k}}w_{\mathbf{k}}\left|\braket{m,\mathbf{k}+\mathbf{q}|e^{i\mathbf{q}\cdot\mathbf{r}}|n,\mathbf{k}}\right|^2\\
\times\delta(\varepsilon_{n\mathbf{k}}+B)\,\delta(\varepsilon_{m\mathbf{k}+\mathbf{q}}+B-W),
\label{eq:HBW}
\end{multline}
where $\varepsilon$ are the Kohn–Sham energies relative to $E_\text{F}$, and $w_{\mathbf{k}}$ are the $\mathbf{k}$-point weights. We evaluate Eq.~\eqref{eq:HBW} in the optical limit, using the dipole approximation $e^{i\mathbf{q}\cdot\mathbf{r}}\simeq 1 + i\mathbf{q}\cdot\mathbf{r}$, and retain only interband transitions ($m \neq n$). In this limit, intraband transitions contribute only for $W \to 0$, where the resulting secondaries cannot overcome the surface barrier. 
$H(B|W,\mathbf{q})$ is an unnormalised excitation weight as a function of the initial-state binding energy $B$, measured from the Fermi level $E_{\rm F}$ and conditional on the energy loss $W$.
In our MC scheme, to select $B$ for a given energy loss $W$, we invert
\begin{equation}
\mu_5=\frac{\int_0^B H(B'|W)\,dB'}{\int_0^W H(B'|W)\,dB'},
\label{eq:cum_B}
\end{equation}
where $\mu_5$ is
a uniform random number in $(0,1]$. The denominator
normalises this distribution over the allowed interval
$0\le B\le W$.
The secondary electron is generated with energy $\mathcal{E}_s=W-B$ relative to the Fermi level. Its effective internal kinetic energy is $K_s=\mathcal{E}_s$ or $K_s=\mathcal{E}_s+\Delta_{\mathrm F}$, according to the prescriptions in Sec.~\ref{sec:mc}, and it is then tracked in the same way as the primary electron.
Although the excitation probability for
$W<100~\mathrm{eV}$ is obtained from first-principles
transition matrix elements, the subsequent cascade
is treated semiclassically, without retaining
band- or wave-vector-resolved dynamics of the
excited electronic states.
The matrix elements were computed using an in-house routine based on the \texttt{epsilon.x} module of QE. The Dirac delta functions in Eq.~\eqref{eq:HBW} were represented by Lorentzian functions, $\delta_\Gamma(x)=\Gamma/[\pi(x^2+\Gamma^2)]$, with a broadening parameter $\Gamma=0.01$~eV.
\begin{figure*}[tbp]
\centering
\begin{overpic}[width=0.95\linewidth]{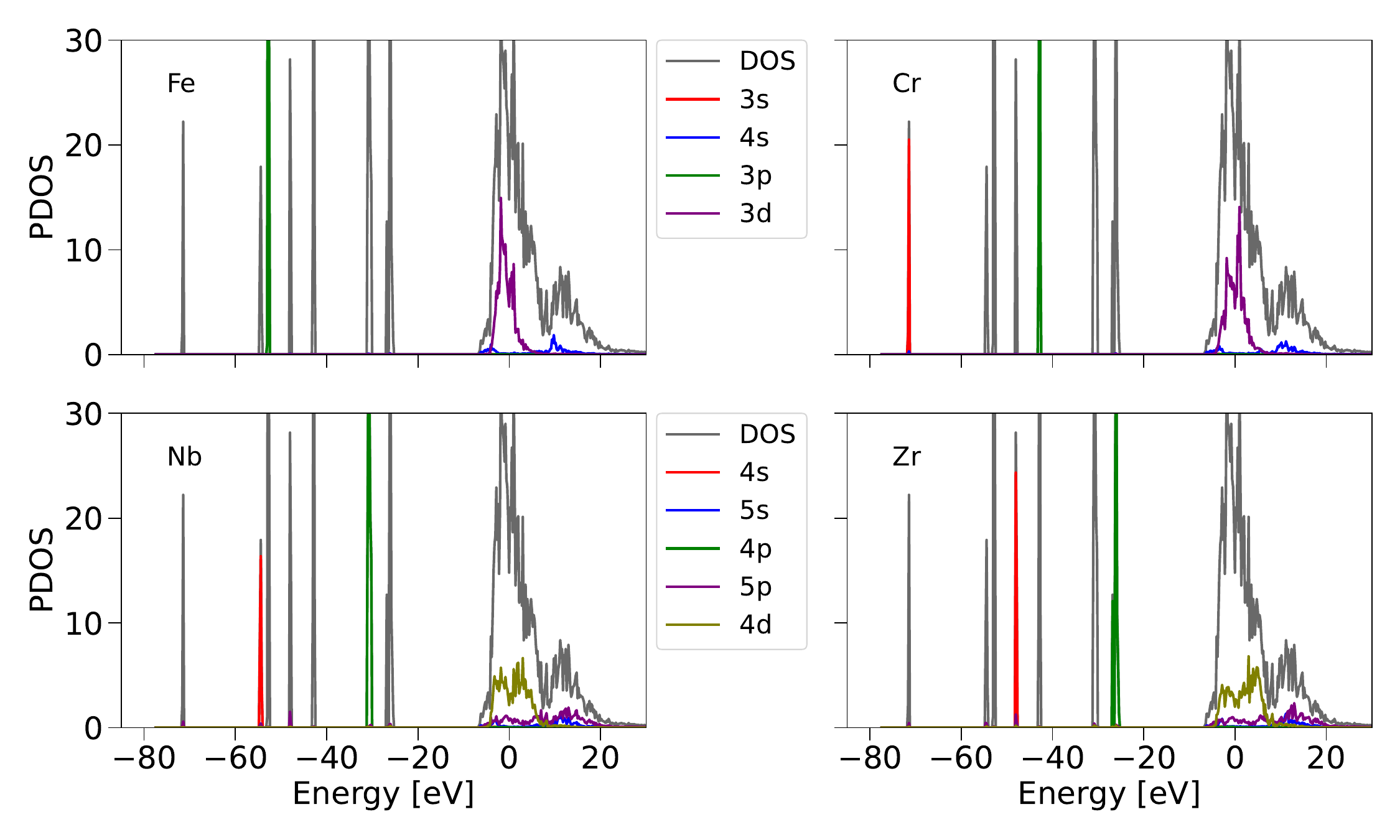}
  \put(10,58){\small\bfseries (a)}
  \put(62,58){\small\bfseries (b)}
  \put(10,31.5){\small\bfseries (c)}
  \put(62,31.5){\small\bfseries (d)}
\end{overpic}
\caption{Projected density of states of Fe–Cr–Nb–Zr
for (a) Fe, (b) Cr, (c) Nb, and (d) Zr,
calculated using USPP-PBE pseudopotentials
for a representative atomic configuration.
Energies are referenced to the Fermi level, $E_{\mathrm{F}}$, which is set to $0~\mathrm{eV}$. The Fe $3s$ contribution lies outside of the plotting range, at $-86.8$~eV.
The total DOS is shown in grey.
The sharp peaks below $-20~\mathrm{eV}$
are quasi-atomic semi-core levels.}
\label{fig:pdos}
\end{figure*}
The number of empty states required by Eq.~\eqref{eq:HBW} increases with $W$, restricting its use to $W < 100\eV$. For $W\geq100~\mathrm{eV}$, we set \(H(B \mid W) = \mathrm{DOS}(-B)\), with the DOS extended to deep core levels as follows. Shallow semi-core states that are included in the pseudopotentials appear as sharp, nearly atomic peaks in the projected DOS. For each element, we aligned the tabulated atomic binding energies~\cite{Bearden1967,Williams2009XDB} to the DFT position of the corresponding reference level and represented each deeper level by a Gaussian weighted by its occupancy. For example, in our calculation the Fe~$3s$ level lies $86.8\eV$ below $E_\text{F}$, compared with the tabulated value of $91.3\eV$. The resulting rigid shift of $4.5\eV$ places the Fe~$2s$ level at $840.1\eV$ instead of $844.6\eV$. At fixed electron energies between 0.5 and 10 keV, 83–92\% of inelastic events involve energy losses below 100 eV (Sec. \ref{sec:cumulative}) and are therefore treated using the first-principles transition matrix element distribution \(H(B \mid W)\). With the adopted cutoff \(W_{\max} = E/2\), this description applies to all allowed energy losses for \(E < 200\) eV.

\subsection{Work function}
\label{sec:wf_methods}

The work function was obtained from slab calculations for each of the eight configurations. The slab consists of $1\times1\times5$ repetitions of the 16-atom supercell (80 atoms, ten bcc lattice constants thick, exposing (001) surfaces), with an additional atomic layer of 4 atoms, identical to that at the bottom interface, added on top, giving a total of 84 atoms. The slab is separated from its periodic images by a vacuum region 15 supercells thick ($\approx94$~\AA). The vacuum thickness was determined by confirming that the electrostatic potential remains constant in the vacuum region. The three lowermost atomic layers of the periodically repeated slab were kept fixed at their bulk positions, while the remaining layers were allowed to relax.
The work function for the top surface was evaluated using the vacuum potential on that side of the slab. Since the relaxed top and bottom surfaces are inequivalent, the influence of spurious electrostatic coupling between periodic images across the vacuum region was assessed using a dipole correction~\cite{Neugebauer1992,Bengtsson1999}.
The work function is given by $\chi = \Phi_{\mathrm{vac}} - \epsilon_\mathrm{F}$, where $\Phi_{\mathrm{vac}}$ is the plane-averaged electrostatic potential (ionic plus Hartree) in the vacuum region and $\epsilon_\mathrm{F}$ is the Fermi energy of each slab. These calculations were performed at the $\Gamma$ point after convergence tests with the larger crystalline cell.

\section{Results and discussion}
\label{sec:results}
%% ======================================================================
\subsection{Electronic structure}

All three exchange–correlation/pseudopotential combinations predict a metallic ground state with very similar DOS near $E_{\mathrm{F}}$ (Appendix~\ref{app:convergence}). {The projected DOS (Fig.~\ref{fig:pdos}) shows a valence region dominated by strongly hybridised $d$ states, with a lower onset 6.59~eV below the Fermi level, and a series of sharp, quasi-atomic semi-core levels: the Zr~$4p$, Nb~$4p$, Cr~$3p$, and Fe~$3p$ states at approximately 27, 31, 43, and 53~eV below $E_\text{F}$, respectively, together with the corresponding $s$ shells at larger binding energies (Zr~$4s$, Nb~$4s$, and Cr~$3s$ near 48, 54, and 71~eV). These levels are essentially unaffected by the chemical environment and serve as reference levels in the core extension of the DOS (Sec.~\ref{sec:HBW}) to determine the electron binding energy. This onset is used as the effective band reference for the MC prescription with $\Delta_{\mathrm F}=6.59~\mathrm{eV}$, as described in Sec.~\ref{sec:mc}.}
\subsection{Elastic scattering}
\label{sec:elastic}

\begin{figure}[tbp]
\centering
\begin{overpic}[width=0.99\columnwidth]
              {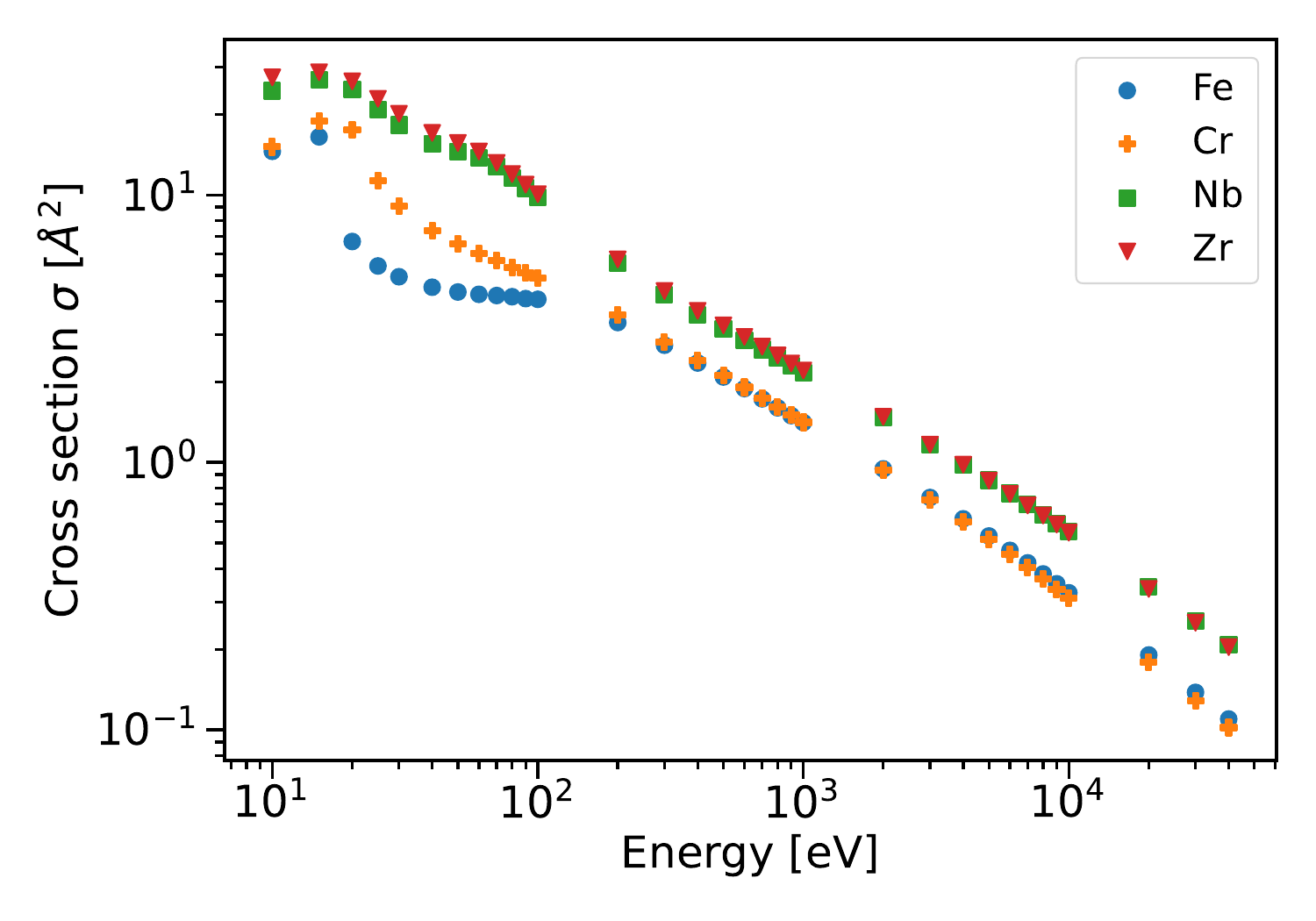}
  \put(1,65){\small\bfseries (a)}
\end{overpic}
\par\vspace{2pt}
\begin{overpic}[width=0.99\columnwidth]
              {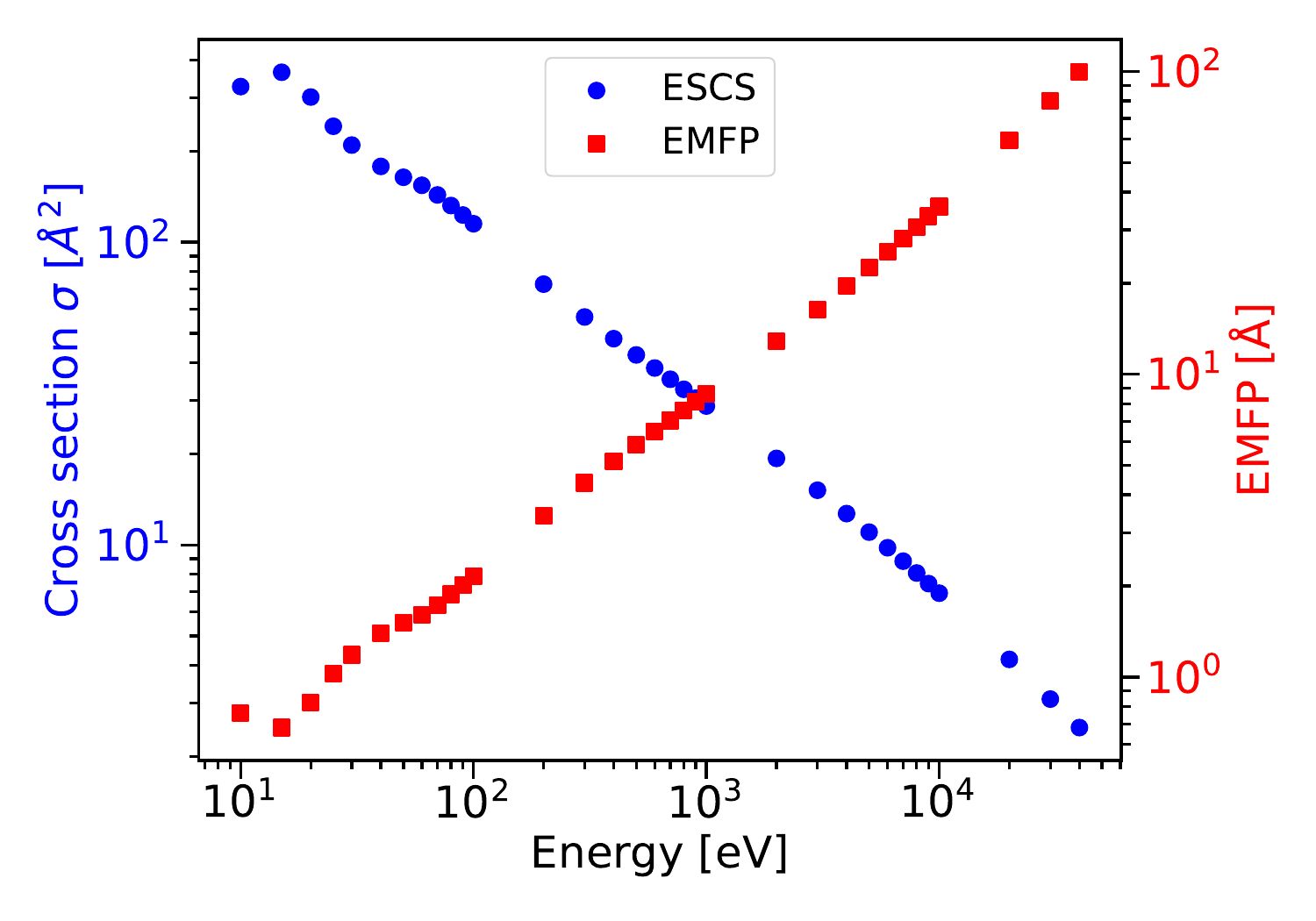}
  \put(1,65){\small\bfseries (b)}
\end{overpic}
\par\vspace{2pt}
\begin{overpic}[width=0.99\columnwidth]
              {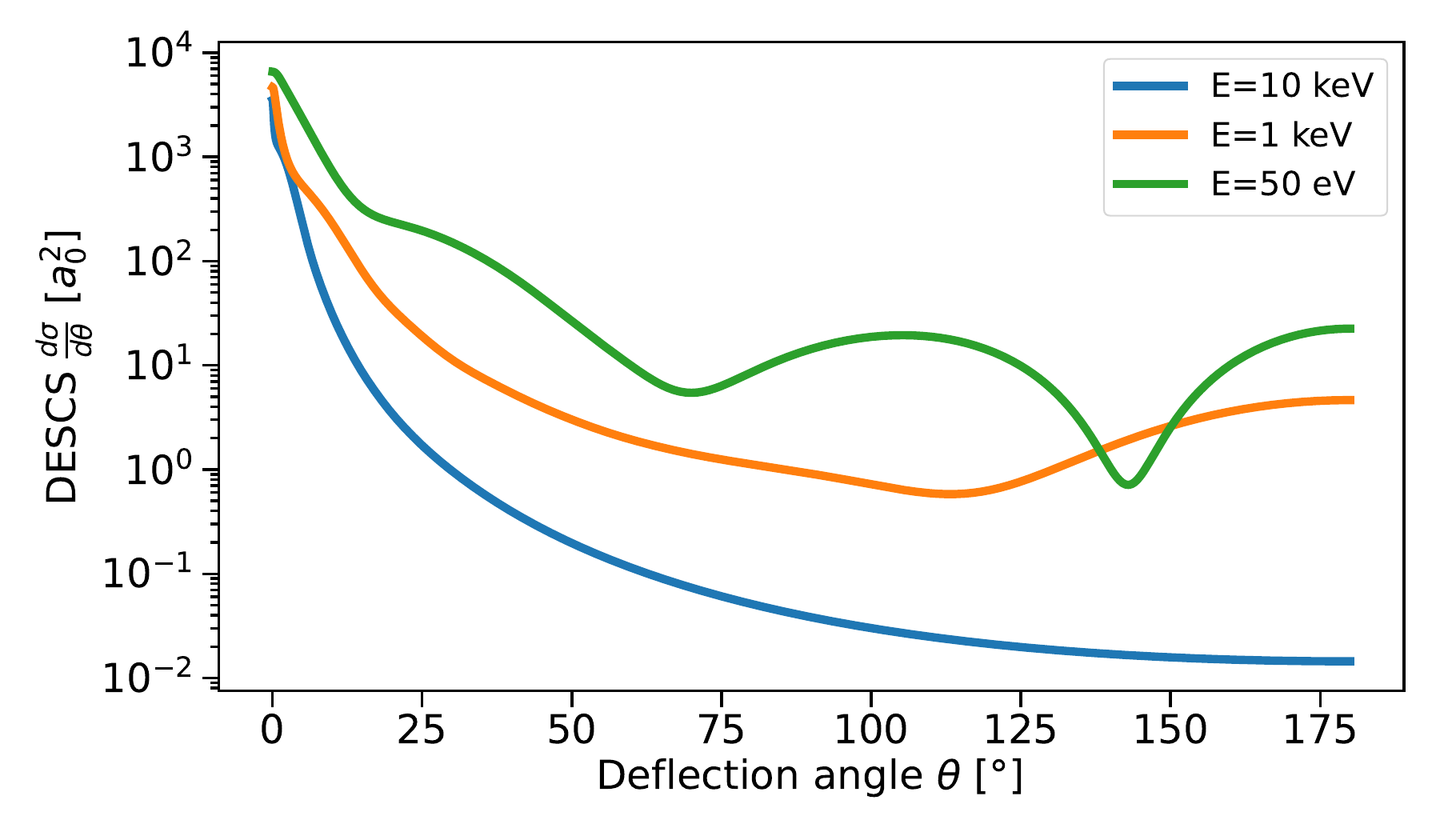}
  \put(1,58){\small\bfseries (c)}
\end{overpic}
\caption{(a) Total elastic scattering cross sections
of Cr, Fe, Nb, and Zr in the alloy
(muffin-tin radii from Eq.~\eqref{eq:rmt}).
(b) Elastic scattering cross section of the 16-atom cell (blue points, left axis) and elastic mean free path (red points, right axis) of Fe–Cr–Nb–Zr.
(c) Differential elastic scattering cross section
of Fe–Cr–Nb–Zr at 50 eV, 1 keV, and 10 keV.}
\label{fig:elastic}
\end{figure}

Figure~\ref{fig:elastic}(a) shows the total elastic scattering cross sections of the four constituents in the alloy environment. The cross sections generally decrease with increasing energy and follow a power law above $\sim\!10^3\eV$. Below $\sim\!100\eV$, where the electron wavelength becomes comparable to interatomic distances in solids, the cross sections reflect the details of the atomic potentials, and the heavier Nb and Zr scatter more strongly than Fe and Cr. The resulting EMFP of the alloy [Fig.~\ref{fig:elastic}(b)] is 2.2, 8.6, and 36~\AA\ at 0.1, 1, and 10~keV, respectively. Across the whole energy range it is shorter than the IMFP (Sec.~\ref{sec:imfp}), by a factor of 1.4–3.5 between 50~eV and 10~keV, and by more than an order of magnitude at
$10~\mathrm{eV}$. Electrons therefore undergo, on average, roughly 1.4 to 3.5 elastic collisions per inelastic event above $50~\mathrm{eV}$. At lower energies, more frequent elastic scattering promotes angular randomisation of the slow secondaries. As the energy increases, the DESCS [Fig.~\ref{fig:elastic}(c)] becomes increasingly forward-peaked and approaches a screened Rutherford angular dependence.

\subsection{Energy loss function and configurational disorder}
\label{sec:elf}

\begin{figure}[tbp]
\centering
\includegraphics[width=\columnwidth]{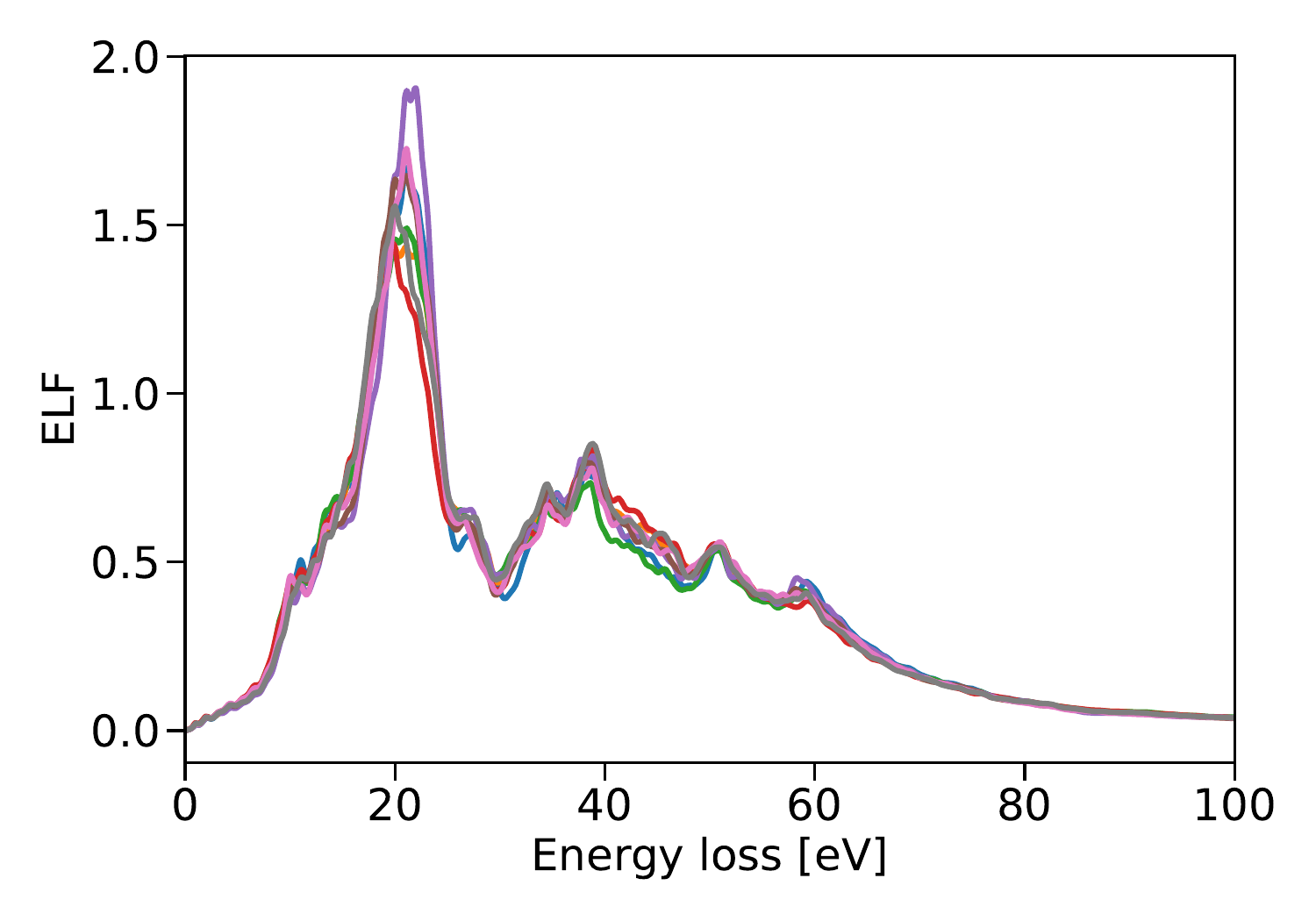}
\caption{Energy loss functions computed with TDDFPT for eight 16-atom configurations of the bcc alloy in Fig.~\ref{fig:sqs} at $q =1.7\times10^{-4}~\text{\AA}^{-1}$ along [111], used here to approximate the optical limit ($q = 0$).}
\label{fig:elf}
\end{figure} 
\begin{figure*}[tbp]
\centering

\begin{overpic}[width=0.95\columnwidth]
              {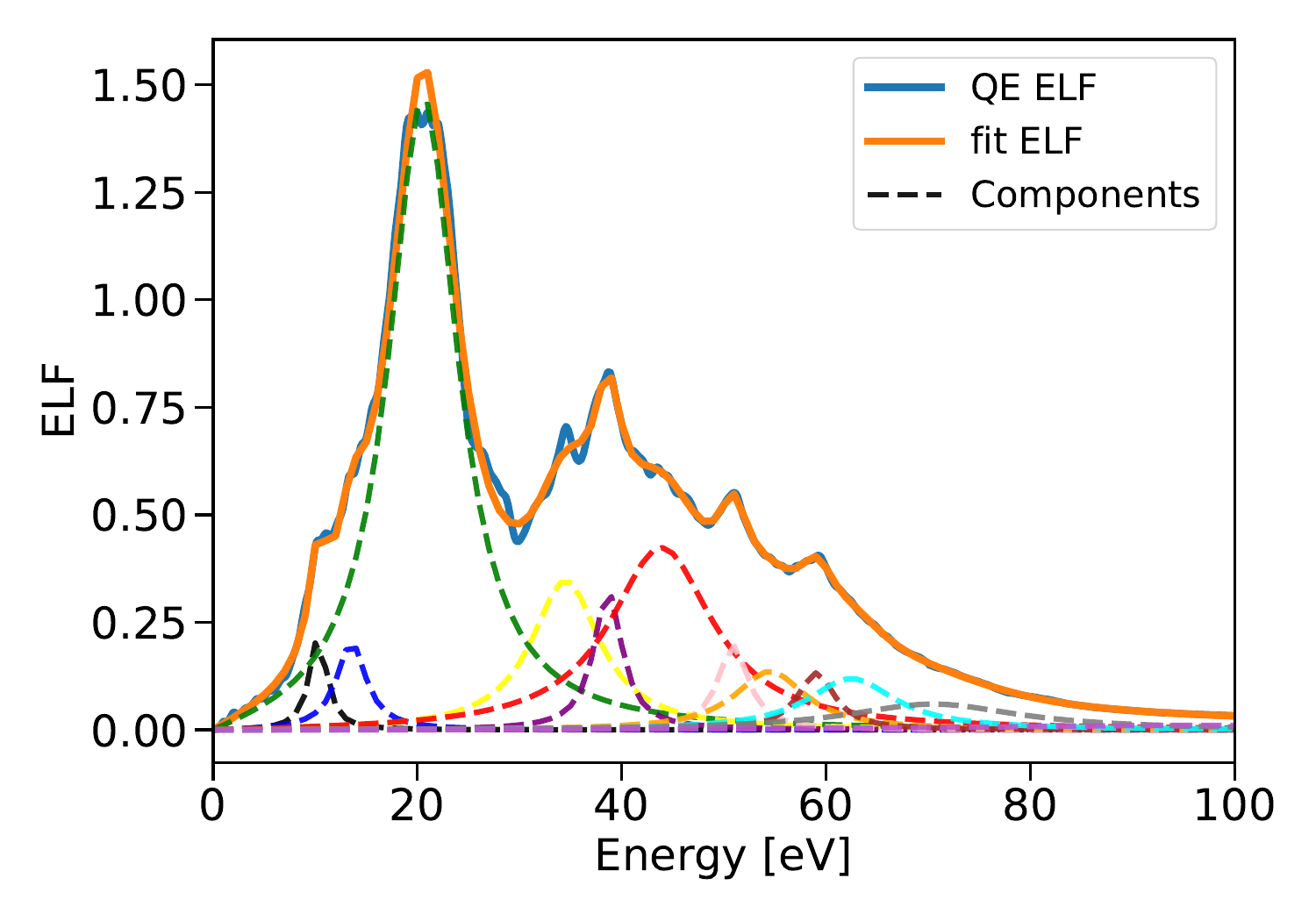}
  \put(1,70){\small\bfseries (a)}
\end{overpic}
\hfill
\begin{overpic}[width=0.98\columnwidth]
              {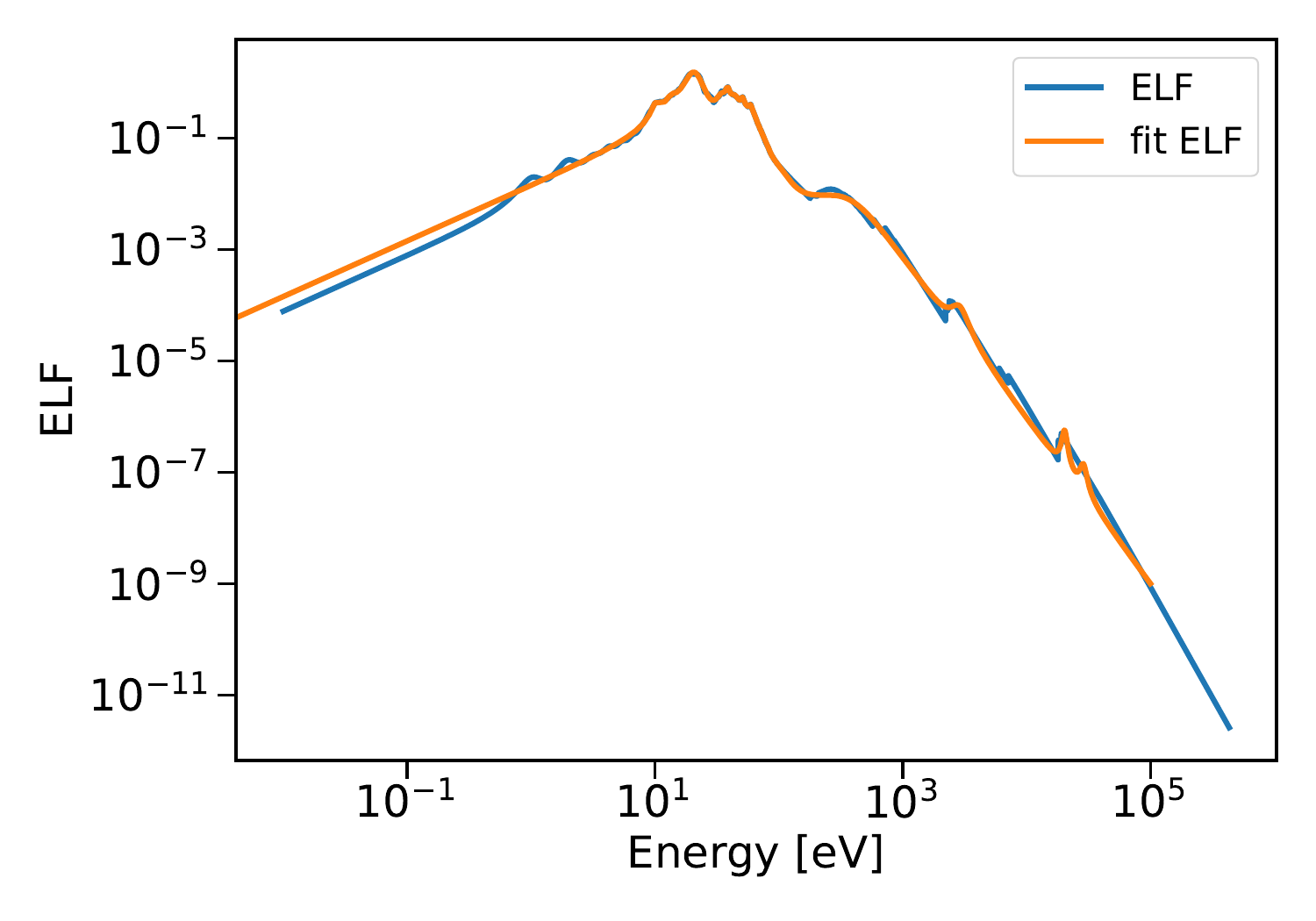}
  \put(1,70){\small\bfseries (b)}
\end{overpic}
\par\vspace{4pt}

\begin{overpic}[width=0.98\columnwidth]{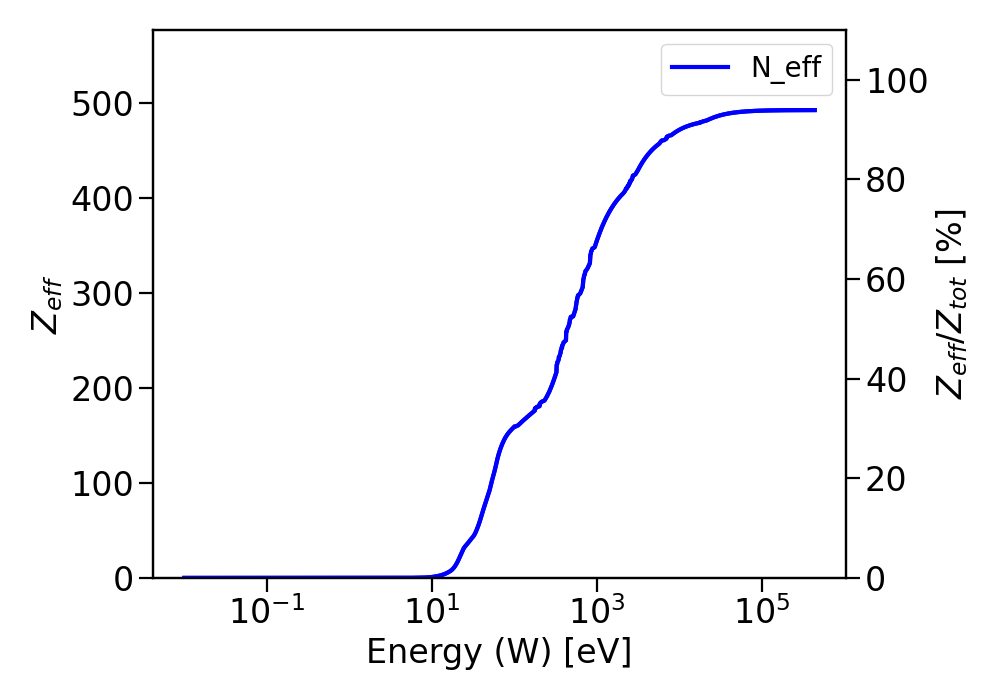}
  \put(1,66){\small\bfseries (c)}
\end{overpic}
\hfill
\begin{overpic}[width=0.95\columnwidth]{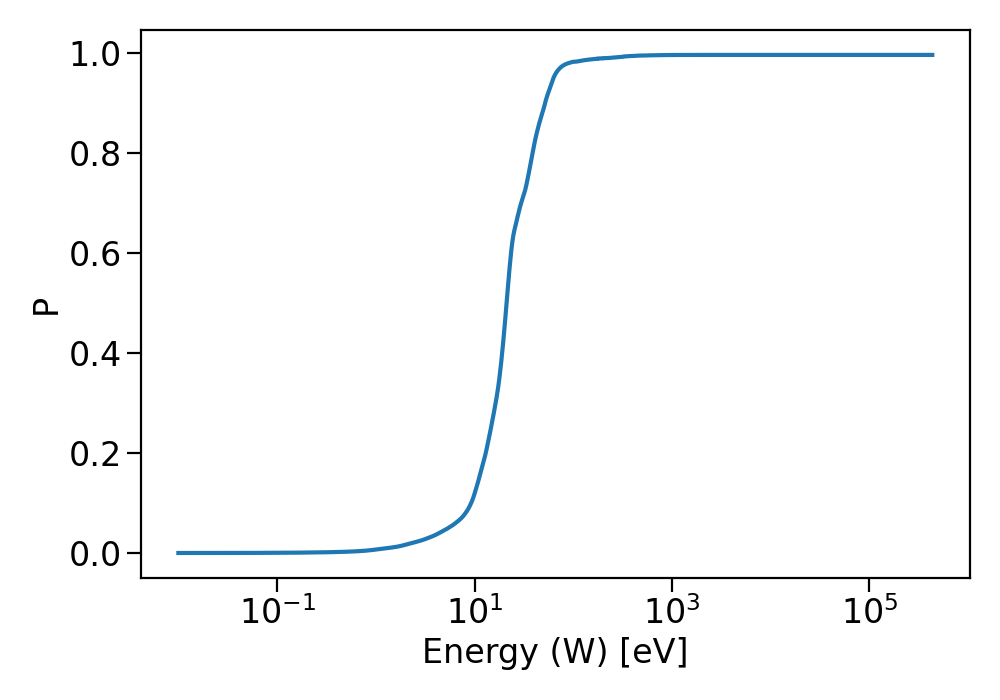}
  \put(1,66){\small\bfseries (d)}
\end{overpic}

\caption{(a) Drude--Lorentz fit
[Eq.~\eqref{eq:drude}] of the optical ELF for one
HEA configuration below 100~eV, showing the
individual oscillators.
(b) The same fit over the full energy range,
including the core-level extension.
(c) Effective number of electrons $Z_{\mathrm{eff}}$ from the $f$-sum rule, evaluated using the numerical optical ELF before the Drude--Lorentz fit (right axis: fraction of $Z_{\mathrm{tot}}=524$).
(d) Perfect-screening sum rule.}
\label{fig:elf_fit}
\end{figure*}

\begin{figure}[tbp]
\centering

\begin{overpic}[width=0.98\columnwidth]{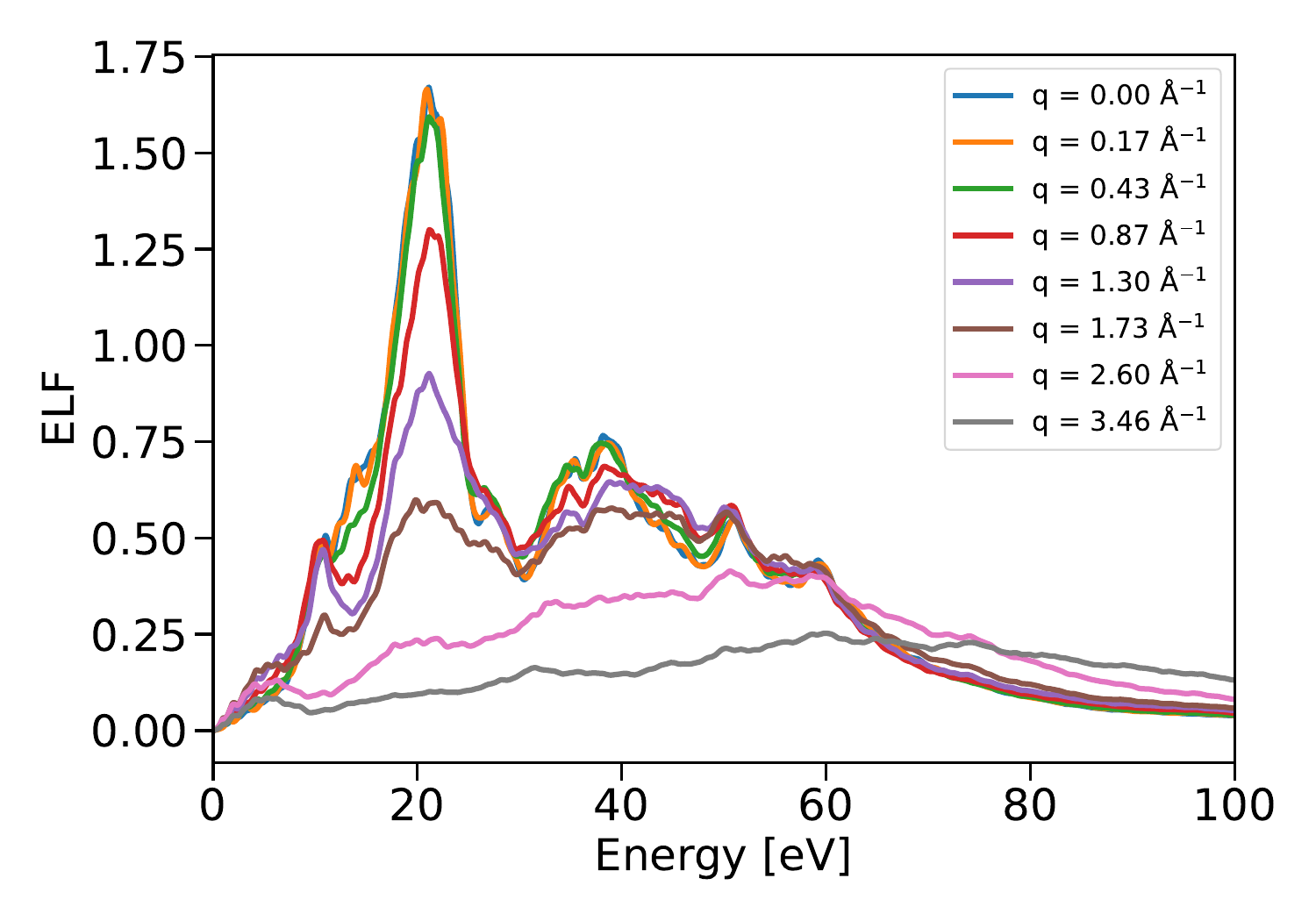}
  \put(1,70){\small\bfseries (a)}
\end{overpic}
\par\vspace{2pt}
\begin{overpic}[width=0.98\columnwidth]
{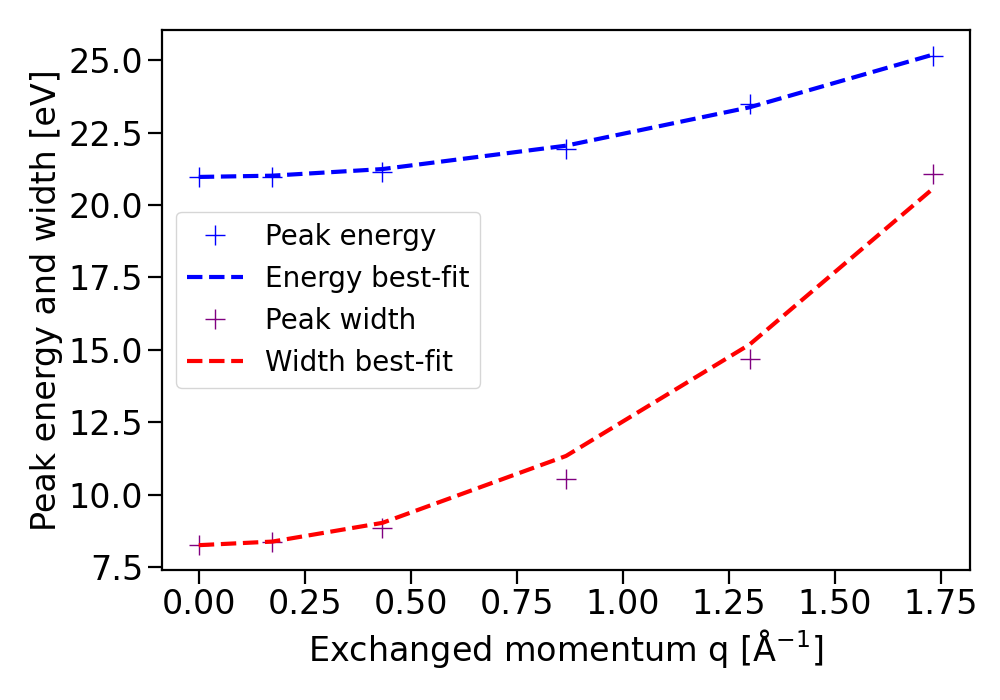}
\put(1,70){\small\bfseries (b)}
\end{overpic}
\caption{(a) TDDFPT ELF for one configuration at
increasing momentum transfer $q$.
(b) Energy and width of the plasmon oscillator
as functions of $q$ (symbols), calculated from
first principles, with fits to
Eq.~\eqref{eq:dispersion} (dashed lines).}
\label{fig:elf_q}
\end{figure}

The optical ELFs of the eight configurations are compared in Fig.~\ref{fig:elf}. All spectra are dominated by a single broad peak at $20.8 \pm 0.7$~eV (range 19.8–22.0~eV), which characterises a bulk plasmon excitation. Its energy is close to the free-electron estimate, $\hbar\omega_p = 22.6\,\text{eV}$, obtained with 5.75 valence electrons per atom at the computed density. In addition, it exhibits a positive, plasmon-like dispersion (see Fig.~\ref{fig:elf_q}): for the SQS reference configuration shown in Fig.~\ref{fig:sqs}, its energy increases from $21\,\text{eV}$ at $q = 0$ to $25\,\text{eV}$ at $q = 1.73\,\text{\AA}^{-1}$, while the fitted width parameter grows from $\approx 8.26\,\text{eV}$ to $\approx 20.5\,\text{eV}$ [Fig.~\ref{fig:elf_q}(b)], consistent with enhanced decay into electron–hole pairs at larger momentum transfer.\\
\indent 
Moreover, the spectral line shape of the optical ELF exhibits weaker features at approximately 35, 39, 51, and 59~eV. We tentatively attribute the latter to excitations from the Zr/Nb~$4p$ and Cr/Fe~$3p$ semi-core levels identified in Fig.~\ref{fig:pdos}. These features lie 6–8~eV above the corresponding binding energies, consistent with the delayed maxima commonly observed at shallow-core edges.\\
\indent
Configurational disorder has a markedly different effect on the shape and weight of the spectrum. The peak positions are nearly configuration-independent, but the plasmon peak height varies from 1.44 to 1.91, i.e. by up to 25\% of its maximum value (relative standard deviation 9\%). In contrast, the spectral weight integrated over 1–100 eV, $\int \ELF\,dW$, and the first moment of the ELF, $\int W\,\ELF\,dW$, which enters the $f$-sum rule, vary by only 1.1\% and 1.2\% (relative standard deviation) across the ensemble. The inverse moment, $\int \ELF\,W^{-1}\,dW$, which enters the $ps$-sum rule, varies by only 0.18\%.\\
\indent 
Because the electron density is determined by composition and volume, changes in the local chemical arrangement primarily redistribute oscillator strength, presumably by altering the interband damping of the plasmonic mode. The near conservation of the optical spectral weight is consistent with the weak dependence of the IMFP on configurational disorder, because the IMFP is determined by integrals of the finite-momentum ELF over the kinematically accessible region.\\
\indent 
The fit of Eq.~\eqref{eq:drude} reproduces the optical ELF over the entire energy range [Fig.~\ref{fig:elf_fit}(a,b)]. The low-energy oscillators capture the main spectral features, while the high-energy oscillators reproduce the core-excitation edges obtained from the X-ray form factors. Introducing an additional activation (edge) function improves the fit near the edges, but leaves the DIIMFP and IMFP unchanged, so it was not used. 
Before the Drude–Lorentz fit, the numerical optical ELF, constructed by combining the ab initio response with the NIST contribution, recovers 492 of the 524 electrons in the supercell (94\%) in the $f$-sum rule up to $W \simeq 10^5~\mathrm{eV}$ [Fig.~\ref{fig:elf_fit}(c)].
For the representative fitted ELF parametrised in Table~\ref{tab:elf_fit}, the corresponding integral yields approximately 473 electrons (90\%), reflecting a further reduction in the energy-weighted spectral integral introduced by the parametrisation.
The $ps$-sum rule, which is dominated by the low-energy ab initio part of the spectrum, is satisfied almost exactly [Fig.~\ref{fig:elf_fit}(d)], providing a consistency check on the accuracy of the calculated low-energy
dielectric response.
The approximate $6\%$ deficit in the $f$-sum of the numerical optical ELF before fitting is comparable in magnitude to deviations reported for optical energy-loss datasets of transition metals, including Cr, Fe, and Nb~\cite{Shinotsuka2015}.
Possible sources of this deficit include incomplete
high-energy spectral weight, the finite integration
range, and the matching between the ab initio and NIST
contributions. The sensitivity of sum-rule integrals
to the energy range and optical dataset is discussed
in Refs.~\cite{Tanuma1993,Imtiaz2024,Chen2026}.

\subsection{Inelastic mean free path}
\label{sec:imfp}

\begin{figure}[tbp]
\centering
\begin{overpic}[width=\columnwidth]{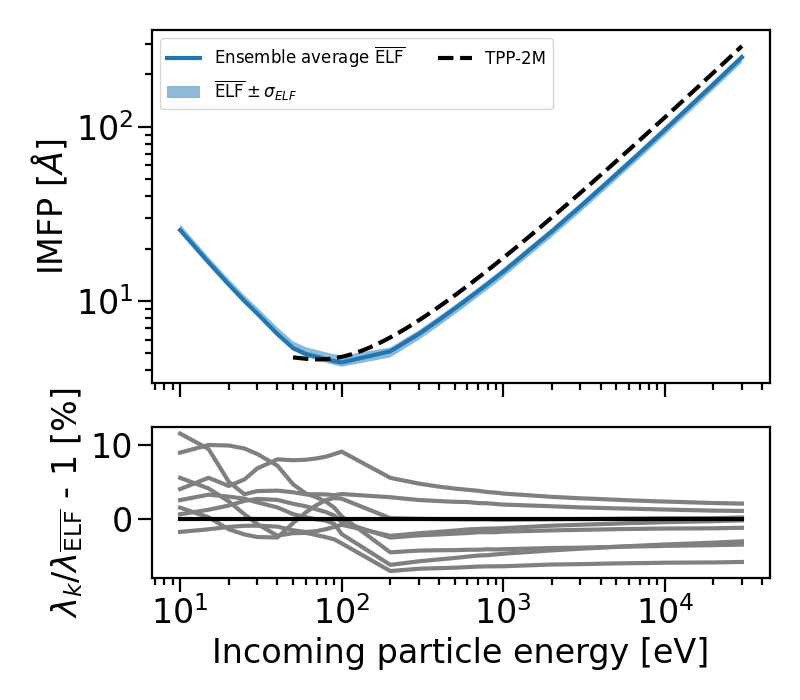}
  \put(12,85){\textbf{(a)}}
  \put(12,36){\textbf{(b)}}
\end{overpic}
\caption{
(a) Inelastic mean free path of Fe--Cr--Nb--Zr
computed from the ensemble-averaged ELF
(solid line) and from the two sensitivity
spectra $\ELF_{\pm}^{\mathrm{sens}}(q,W)$
obtained by independently fitting and extending
the optical envelopes
$\overline{\ELF}(0,W)\pm\sigma_{\ELF}(0,W)$
to finite momentum transfer (shaded band),
compared with the TPP-2M prediction for the
same composition and density
(dashed line)~\cite{TPP2M1994}.
(b) Relative deviations $100(\lambda_k/\lambda_{\overline{\ELF}}-1)$
in percent for the eight configurations, where
$\lambda_{\overline{\ELF}}$ is the IMFP calculated
from the ensemble-averaged ELF. The horizontal
black line marks zero deviation.}
\label{fig:imfp}
\end{figure}

The solid line in Fig.~\ref{fig:imfp}(a) shows the IMFP obtained from the ensemble-averaged ELF using Eq.~\eqref{eq:imfp}. The IMFP exhibits the characteristic shape~\cite{Dapor2006,Azzolini2020}, with a minimum of 4.4~\AA\ at $E \approx 100\eV$ for the ensemble-averaged ELF. It reaches 14.7~\AA\ at 1~keV and 96~\AA\ at 10~keV. Across the eight configurations, the minimum IMFP
ranges from 4.1 to 4.8~\AA. Between 50~eV and 5~keV,
the relative standard deviation of the IMFP is
2.7--3.1\%, and the maximum absolute relative deviation
from the IMFP calculated using the ensemble-averaged
ELF is 9.1\% [Fig.~\ref{fig:imfp}(b)]. Despite the $25\%$ variation in plasmon peak height, the two sensitivity spectra $\ELF_{\pm}^{\mathrm{sens}}$ change the IMFP at its minimum by $-5.6\%$ and $+9.5\%$, respectively, relative to the value obtained from the ensemble-averaged ELF.
Interestingly, the residual configuration-to-configuration spread of the IMFP (2.7–3.1\%) is larger than that of the low-order optical ELF moments (0.18–1.2\%), and the offsets of the individual configurations depend only weakly on energy above $\sim\!1\,\mathrm{keV}$ [Fig.~\ref{fig:imfp}(b)]. This suggests that part of the spread arises from the oscillator fits and dispersion parameters in Eqs.~\eqref{eq:drude} and \eqref{eq:dispersion}, rather than from the TDDFPT optical spectra themselves.\\
\indent
For comparison, Fig.~\ref{fig:imfp} also shows
(dashed black line) the Tanuma--Powell--Penn modified
formula (TPP-2M)~\cite{TPP2M1994}, evaluated with
5.75 valence electrons per atom, a calculated density
of $7.81$~g\,cm$^{-3}$, and a zero band gap.
Between 1 and 10~keV, where the result is insensitive to the choice of
$W_{\max}$, the calculated IMFPs are 15--16\% shorter than the TPP-2M
predictions. At 100~eV the calculated IMFP is 8\% shorter than the TPP-2M
value with $W_{\max}=E/2$, and about 30\% shorter with $W_{\max}\approx E$,
the convention underlying the Penn-algorithm IMFPs on which TPP-2M is
based~\cite{TPP2M1994}.
Over the common energy range, this model dependence exceeds the relative standard deviation of the IMFP across the eight configurations.
TPP-2M is a semi-empirical predictive expression developed from optical-data-based IMFP calculations for elemental solids and compounds, which it reproduces with root-mean-square deviations of about $10\%$,
although larger deviations occur for some individual transition metals~\cite{Shinotsuka2015,TPP2M1994}.
This comparison quantifies how the predicted IMFP depends on the adopted description of the inelastic response. An independent, material-specific experimental benchmark is needed to establish the relative accuracy of the two approaches for this alloy.
The difference found here plausibly reflects the interband and semi-core spectral weight below 100~eV in the ab initio ELF, which is not captured by a single free-electron plasmon energy. We note that the IMFP does not include phonon scattering contributions, which may become relevant below $\sim\!50\eV$ (above $\sim\!10\,\mathrm{keV}$ relativistic corrections to these non-relativistic expressions may become non-negligible; this regime is not used in the present MC simulations as $E_0\le7\,\mathrm{keV}$).

\subsection{Effects of spin polarisation and spin–orbit coupling on the optical dielectric response}
\label{sec:spin_soc}

\begin{figure}[tbp]
\centering
\includegraphics[width=0.98\columnwidth]
{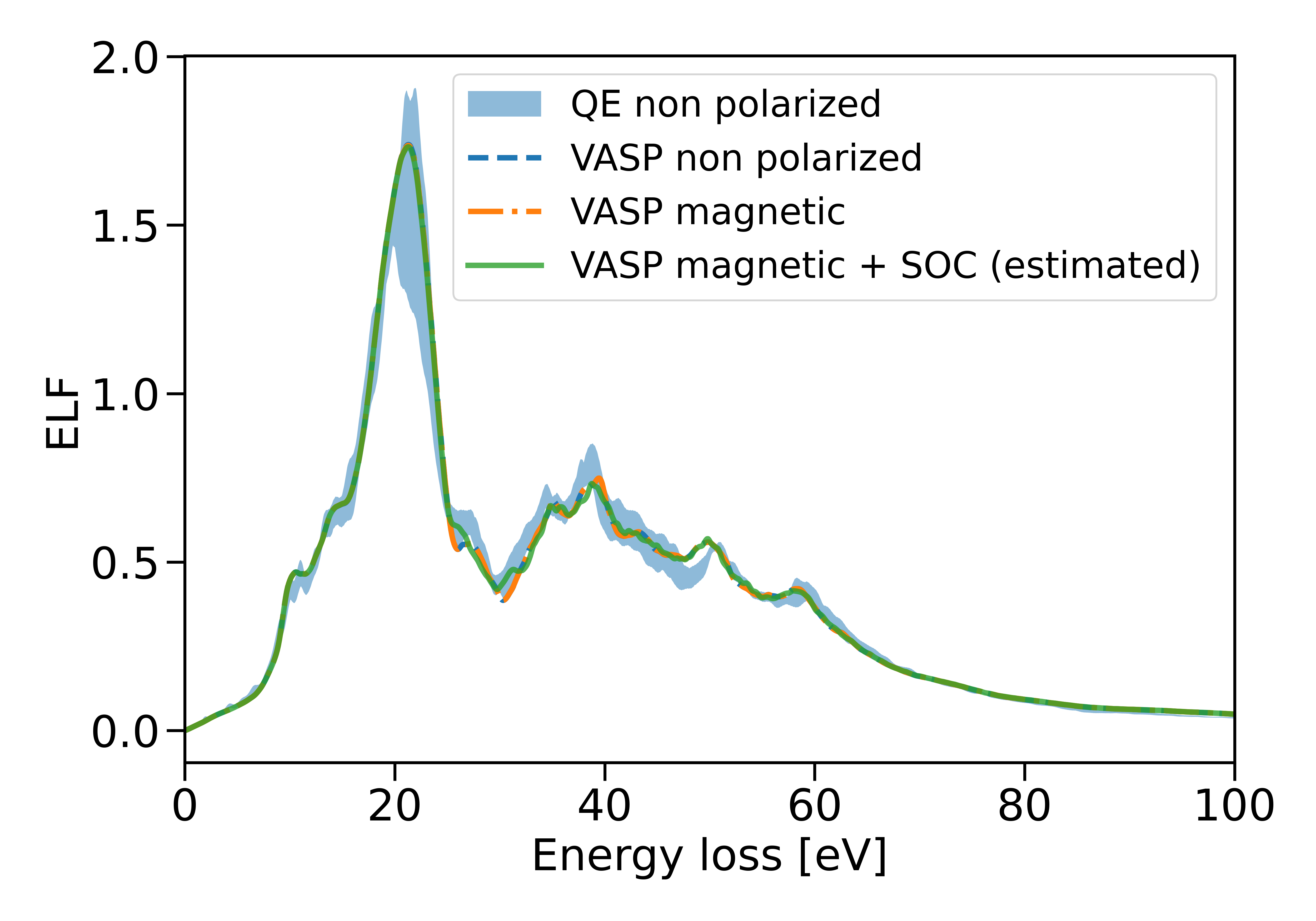}
\caption{Comparison of non-spin-polarised ELFs without SOC (QE, $3\times3\times3$ $k$-points: blue band, pointwise minimum and maximum over the eight configurations; VASP, $8\times8\times8$ $k$-points: blue dashed line), the spin-polarised ELF without SOC (VASP, $8\times8\times8$: orange dash-dotted line), and the spin-polarised ELF with SOC (green line: $8\times8\times8$ spin-polarised ELF plus the SOC-induced change computed on a $4\times4\times4$ grid) for a representative Fe–Cr–Nb–Zr configuration. All VASP ELFs include local-field effects and the ALDA kernel.}
\label{fig:magpro}
\end{figure}
To assess the sensitivity of the inelastic transport inputs to spin polarisation and SOC, we performed additional calculations for one representative configuration selected from the eight structures. These calculations were carried out with the PAW method implemented in VASP~\cite{Kresse1996,Kresse1999}. 
The spin-polarised and non-spin-polarised calculations were performed at the same relaxed geometry, following the protocol described in Sec.~\ref{sec:dft}. 
The optical ELF was obtained from the linear-response dielectric matrix in the optical limit ($q \to 0$, averaged over the three Cartesian directions), including crystal local-field effects and the adiabatic LDA exchange–correlation kernel.\\
\indent To search for magnetic solutions, spin-polarised self-consistent calculations were initiated from four initial spin arrangements, each combining ferromagnetically aligned Fe moments of 1.5--2.5~$\mu_\mathrm{B}$ with a different configuration of Cr moments of $\pm 1$~$\mu_\mathrm{B}$. In all cases, these large initial moments collapsed. Three of the calculations converged to an almost non-magnetic state (local moments $\leq 0.06$~$\mu_\mathrm{B}$), whose energy agrees with that of the non-spin-polarised solution to within 0.04~meV per 16-atom cell. The fourth converged to a weakly ferrimagnetic state with antiparallel Fe moments ($-0.31$ and $+0.18$~$\mu_\mathrm{B}$ on the two most polarised Fe sites), Cr moments $\leq 0.09$~$\mu_\mathrm{B}$, and Nb and Zr moments $\leq 0.03$~$\mu_\mathrm{B}$, yielding a net moment of only 0.040~$\mu_\mathrm{B}$ per 16-atom cell. This ferrimagnetic state lies only 2.5~meV per 16-atom cell (0.16~meV per atom) above the non-magnetic solution, so the two solutions are essentially degenerate. It was used to estimate the effects of spin polarisation on the ELF. SOC was then included non-self-consistently, keeping the density and magnetisation of this state fixed, with the moments oriented along [001]. As described in Sec.~\ref{sec:dft}, the SOC ELF was obtained by adding the SOC-induced change, computed on a $4\times4\times4$ grid, to the $8\times8\times8$ spin-polarised ELF.\\
\indent Figure~\ref{fig:magpro} compares the resulting ELFs. The non-spin-polarised VASP ELF (blue dashed line) closely reproduces the QE ELF for the same configuration. The plasmon peak lies at 21.30~eV instead of 21.11~eV and is 4\% higher, the spectral weight integrated over 1--100~eV agrees to within 1\%, and the variation over 0--100~eV is comparable to the configurational spread of the QE ELFs. The remaining differences can be attributed to the different pseudopotentials and $k$-point grids ($3\times3\times3$ in QE, $8\times8\times8$ in VASP). The VASP ELF lies within the disorder-induced band over the whole plasmon region (12--26~eV) and deviates from it by at most 0.05 elsewhere, mainly near the semi-core features and in the high-energy tail, where the band is narrow.\\
\indent For the configuration investigated, spin polarisation (orange dash-dotted line in Fig.~\ref{fig:magpro}) changes the ELF by at most 0.004: the plasmon peak height decreases from 1.739 to 1.736, and its position is unchanged. Including SOC in the spin-polarised calculation (green line in Fig.~\ref{fig:magpro}) changes the ELF by up to 0.07. These changes are confined to 24--45~eV and are largest near the onsets of the Zr~$4p$ and Nb~$4p$ semi-core excitations, consistent with the spin--orbit splitting of these levels. Below 15~eV, the SOC-induced changes are smaller than 0.001; the position of the plasmon peak is unchanged, and its height decreases by only 0.2\%.\\
\indent 
For the configuration tested, the small changes in the optical ELF suggest a limited influence of spin polarisation and SOC on the inelastic transport inputs. The corresponding IMFPs were not calculated explicitly.

\subsection{Sampling distributions}
\label{sec:cumulative}

\begin{figure*}[tbp]
\centering
\begin{overpic}[width=0.46\linewidth]{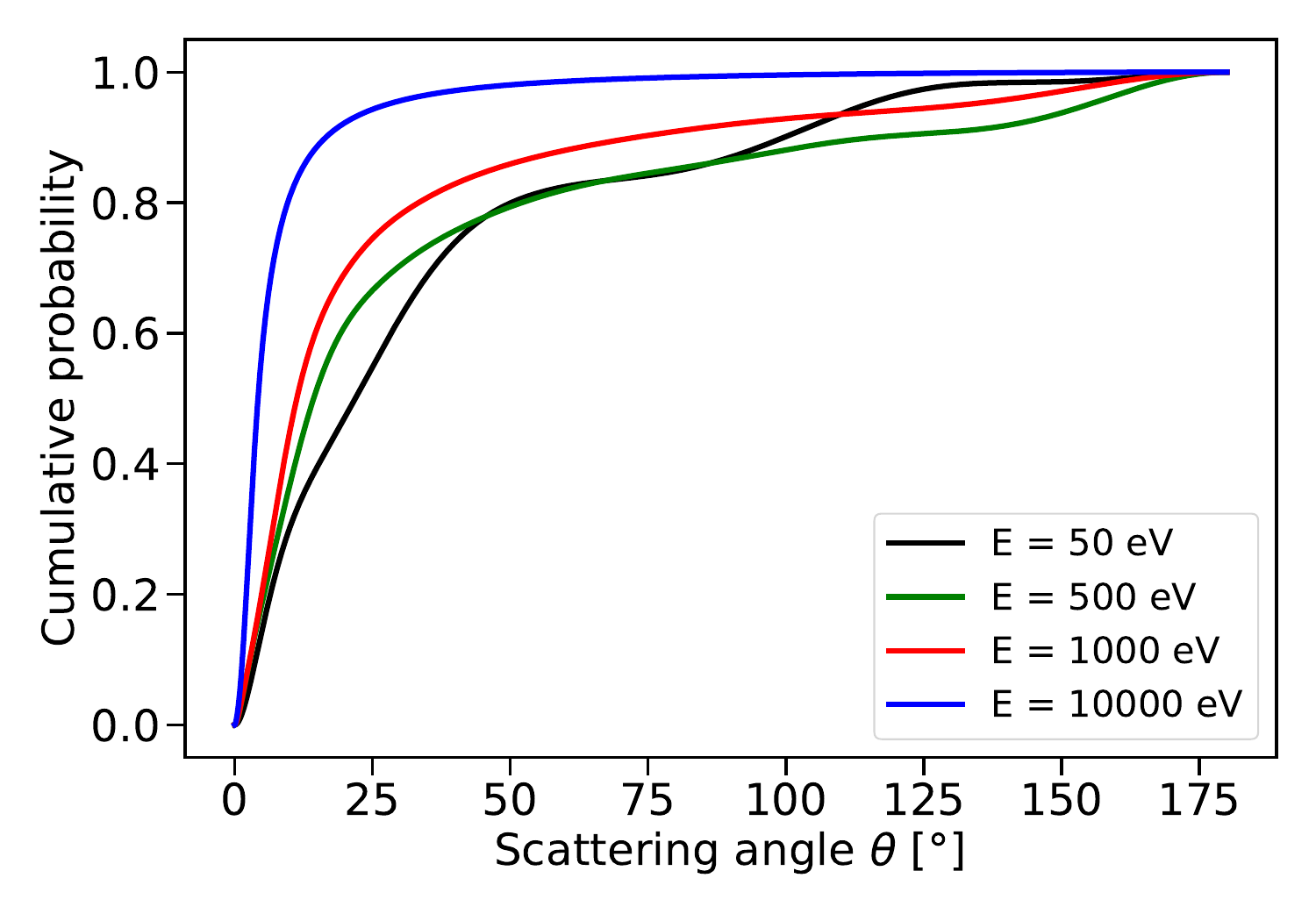}
  \put(1,66){\small\bfseries (a)}
\end{overpic}\hfill
\begin{overpic}[width=0.46\linewidth]{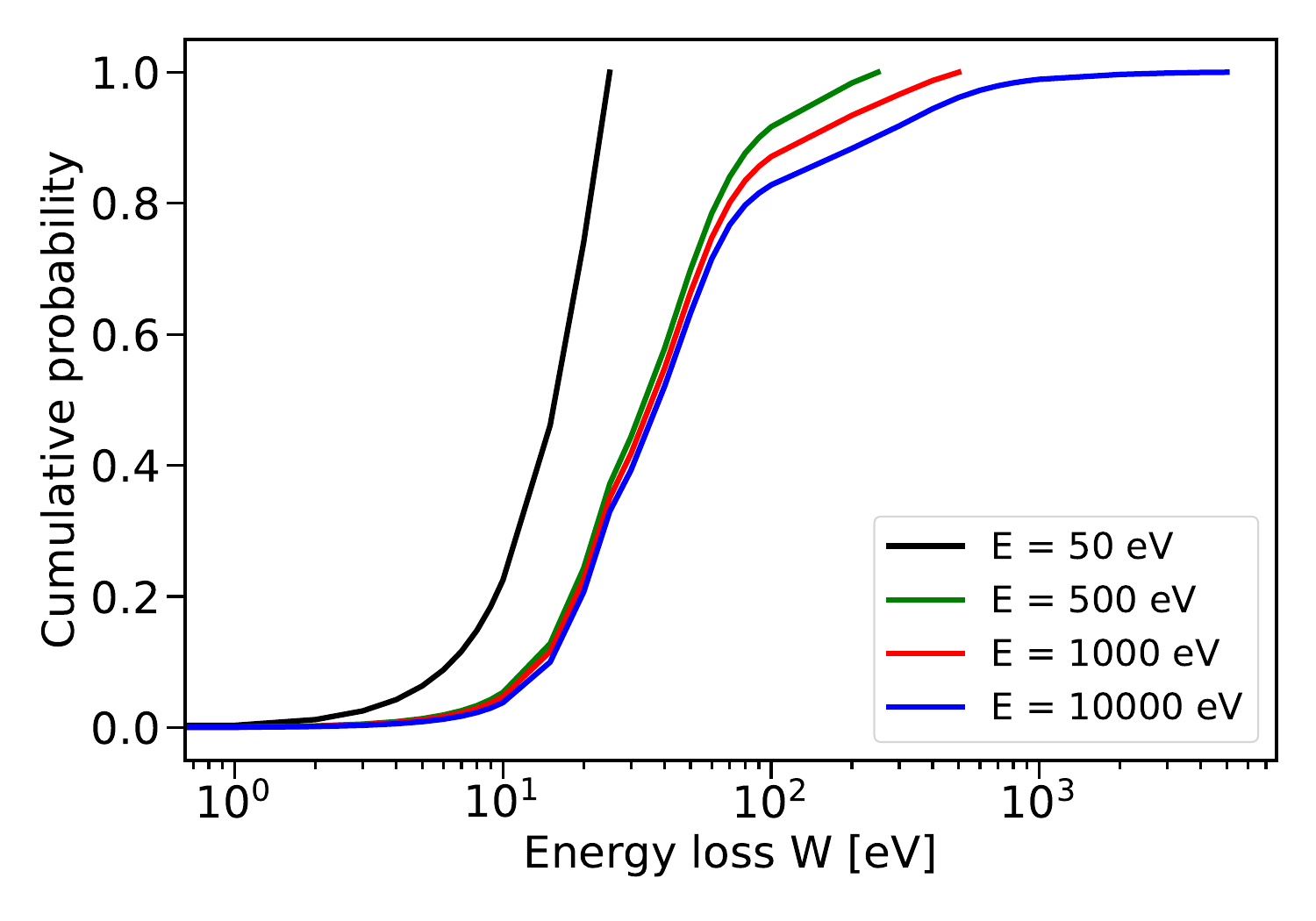}
  \put(1,66){\small\bfseries (b)}
\end{overpic}
\par\vspace{4pt}
\begin{overpic}[width=0.46\linewidth]{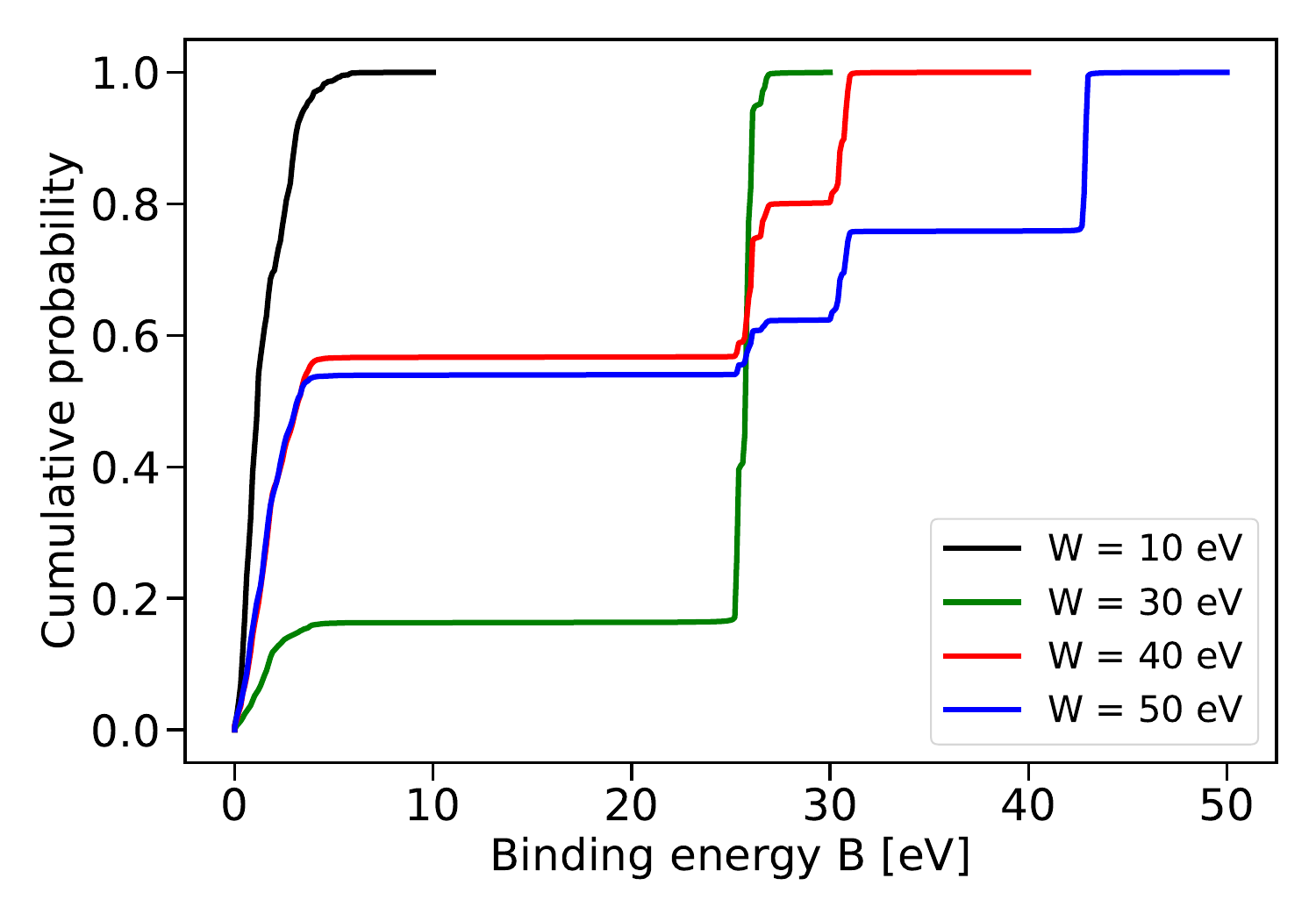}
  \put(1,66){\small\bfseries (c)}
\end{overpic}\hfill
\begin{overpic}[width=0.46\linewidth]{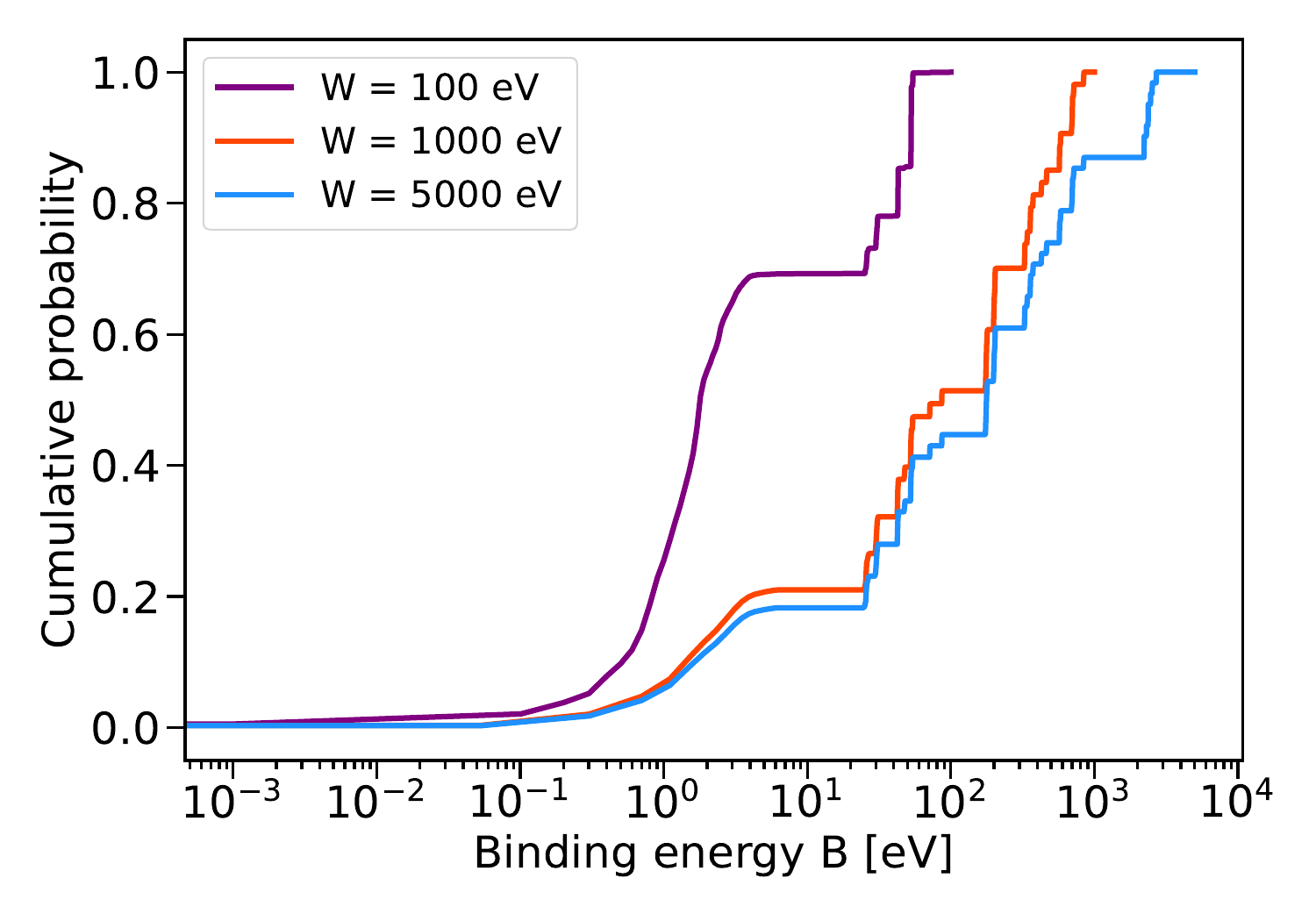}
  \put(1,66){\small\bfseries (d)}
\end{overpic}
\caption{Cumulative probability distributions used in the
MC simulations: (a) elastic scattering angle,
Eq.~\eqref{eq:cum_el}; (b) energy loss,
Eq.~\eqref{eq:cum_inel}, for electron energies $E$ from
50~eV to 10~keV; and (c, d) binding energy of the
excited electron, Eq.~\eqref{eq:cum_B}, for
(c) low ($W \le 50$~eV, ab initio transition matrix
elements) and (d) high ($W \ge 100$~eV, core-extended
DOS) energy losses.}
\label{fig:cumulative}
\end{figure*}

Figure~\ref{fig:cumulative} shows the cumulative distributions sampled in the MC, Eqs.~\eqref{eq:cum_el}, \eqref{eq:cum_inel}, and \eqref{eq:cum_B}. As the electron energy $E$ increases, elastic scattering becomes strongly forward-peaked (see Fig.~\ref{fig:cumulative}(a)). The cumulative energy-loss distribution broadens with increasing $E$ [Fig.~\ref{fig:cumulative}(b)], but losses of 10–50~eV, i.e. plasmon and semi-core excitations, remain the most probable even at 10~keV. 
For electron energies between
$0.5$ and $10~\mathrm{keV}$, the median energy loss
is approximately $34$--$38~\mathrm{eV}$, and
$83$--$92\%$ of energy-loss events occur below
$100~\mathrm{eV}$.
The binding energy distributions [Figs.~\ref{fig:cumulative}(c) and \ref{fig:cumulative}(d)] show steps associated with localised semi-core and core levels. For $W = 10$ eV, only valence electrons are excited. As soon as $W$ exceeds the semi-core thresholds, the corresponding levels account for a large share of the excitation probability: at $W = 30\eV$, 84\% of the excitations computed from Eq.~\eqref{eq:HBW} involve the Zr~$4p$ level ($B \approx 26$–$27\eV$).
At $W = 40$ and $50 \eV$, the semi-core contribution (Zr and Nb~$4p$, and Cr~$3p$ for $W = 50 \eV$) is 43\% and 46\%, respectively. Such near-threshold excitations produce secondary electrons with energies of only a few eV, which often do not overcome the surface barrier. For larger losses, an increasing number of deeper levels become accessible and the distribution shifts to larger \(B\). With the DOS-based weighting used for $W \ge 100 \eV$, the median binding energy is 86~eV at $W = 1$ keV and 178~eV at $W = 5$ keV, and fewer than half the excitations involve states with $B \geq 100 \eV$ at $W \leq 3$~keV.\\
\indent The DOS-based weighting assigns a substantial fraction of the transferred energy to binding-energy costs, thereby reducing the secondary-electron kinetic energy relative to $W$. This highlights the importance of accurately accounting for ionisation events using the binding-energy-resolved excitation spectrum.

\subsection{Work function}
\label{sec:wf}
\begin{figure}[tbp]
\centering
\includegraphics[width=0.95\columnwidth]{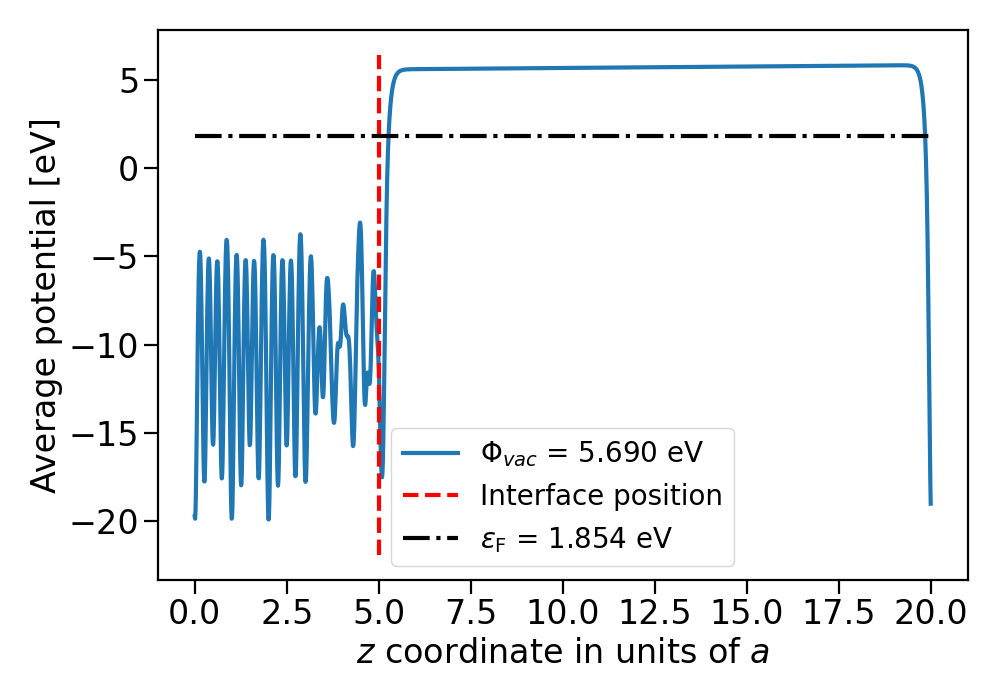}
\caption{Plane-averaged ionic plus Hartree potential across the (001) slab for a representative HEA configuration, with $z$ in units of the supercell parameter $a$. The vacuum level $\Phi_{\mathrm{vac}}$, the Fermi energy $\epsilon_\mathrm{F}$, and the interface position are indicated.}
\label{fig:wf}
\end{figure}
Figure~\ref{fig:wf} shows a representative plane-averaged electrostatic potential for a selected HEA configuration. Inside the slab, the potential oscillates with the $a_{\mathrm{bcc}} / 2$ periodicity of the (001) atomic planes and is flat in the vacuum region. For this configuration, $\Phi_{\mathrm{vac}}=5.690\eV$ and $\epsilon_\mathrm{F}=1.854\eV$, giving $\chi=3.836\eV$. Over the eight configurations, we obtain $\chi=3.936\pm0.130\eV$ (mean $\pm$ standard deviation). Calculations with spin polarisation yield values within this range. The computed work function is lower than the measured polycrystalline values of the individual constituents (4.05–4.5 eV)~\cite{Michaelson1977}. Plausible reasons include the open (001) surface, the presence of the low work function elements Zr and Nb in the surface layers, and the intrinsic uncertainty of PBE work functions, whose error bars are a few tenths of an eV~\cite{DeWaele2016}. Because the work function depends sensitively on surface preparation, our value should be regarded as an estimate for clean, unreconstructed (001) surfaces of the disordered alloy.

\subsection{Monte Carlo simulations}
\label{sec:mc_results}

\subsubsection{Electron yields at normal incidence}

\begin{figure}[tbp]
\centering
\begin{overpic}[width=0.98\columnwidth]{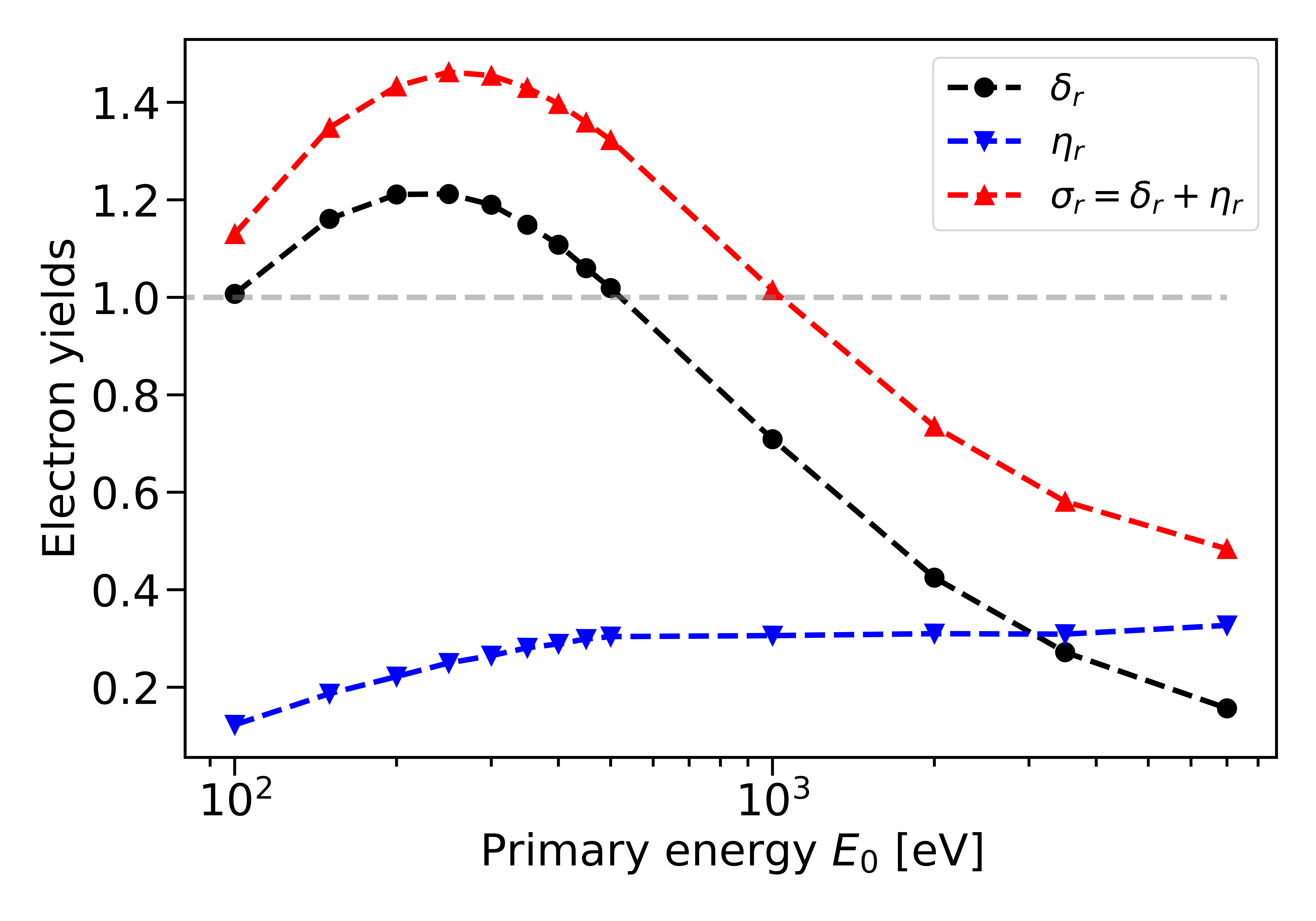}
  \put(5,69){\textbf{(a)}}
\end{overpic}
\begin{overpic}[width=0.98\columnwidth]{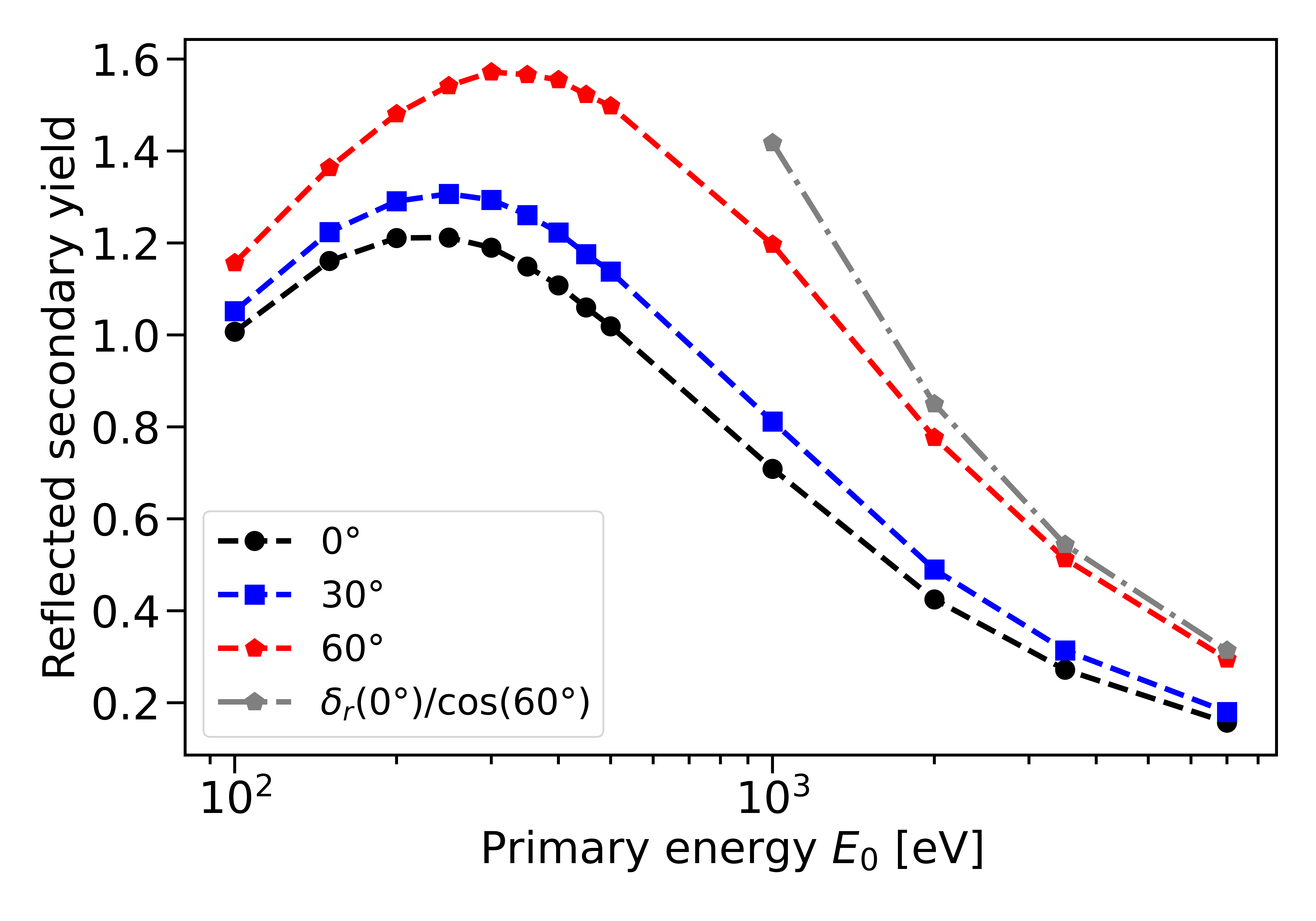}
  \put(5,69){\textbf{(b)}}
\end{overpic}
\caption{(a) Reflected secondary-electron yield $\delta_r$, backscattering coefficient $\eta_r$, and total yield $\sigma_r = \delta_r + \eta_r$ at normal incidence. The grey horizontal line marks unit yield. (b) $\delta_r$ for incidence angles of $0^\circ$, $30^\circ$, and $60^\circ$. The grey dash-dotted line shows
$\delta_r(0^\circ)/\cos 60^\circ$ (secant law) for
$E_0 \ge 1~\mathrm{keV}$.
The calculations use $\overline{\mathrm{ELF}}$, $\chi = 3.936\,\mathrm{eV}$ and $U_0 = \chi+\Delta_{\mathrm F}$, and the lines are guides to the eye.}
\label{fig:yields}
\end{figure}

Figure~\ref{fig:yields}(a) shows the backscattered and reflected secondary-electron yields at normal incidence, computed with the ensemble-averaged $\overline{\mathrm{ELF}}$ and $\chi = 3.936\eV${, using the band-referenced prescription with $K=\mathcal{E}+\Delta_{\mathrm F}$ and $U_0=\chi+\Delta_{\mathrm F}$}. The secondary-electron yield, $\delta_r$, exhibits non-monotonic behaviour. This can be rationalised as follows: at low \(E_0\), secondary electrons are generated close to the surface, but the primary electrons produce few of them. At high \(E_0\), secondary electrons are generated increasingly far below the surface, beyond their characteristic escape depth, and their exponential attenuation before they reach the surface causes \(\delta_r\) to decrease. Above 1 keV we find $\delta_r \propto E_0^{-0.78}$, consistent with the classical proportionality between the SEY and the energy deposited by the primaries near the surface~\cite{Seiler1983}. Among the simulated energies, the maximum value of $\delta_r$ occurs at 250~eV ($\delta_r = 1.212$), while $\delta_r$ is 1.007 and 1.019 at 100 eV and 500 eV respectively. $\delta_r$ exceeds unity at all sampled energies from 100 to 500~eV and falls below unity by 1~keV. The lower crossover lies outside the sampled energy range.\\
\indent 
The backscattering coefficient $\eta_r$ increases from 0.123 at 100~eV to 0.306 at 1~keV, then rises more gradually, reaching 0.327 at 7~keV. This value is close to the $\approx\!0.33$ obtained from Reuter's empirical formula for elemental targets~\cite{Niedrig1982}, whether evaluated at the mean atomic number $\bar Z=32.75$ or averaged over the constituents with mass-fraction weights. Since Reuter's formula is calibrated for primary energies of tens of keV, this agreement provides a semi-quantitative, independent check of the elastic scattering cross sections.
\\
\indent
For an electrically isolated film, the initial charging tendency is determined by the total escaping electron yield, $\sigma_{\mathrm{esc}} = \delta_r + \eta_r + \delta_t + \eta_t$, where $\eta_t$ and $\delta_t$ are the transmission yields for primary and secondary electrons, respectively. For the 200 nm film, transmission is negligible up to 3.5 keV and remains low at 7 keV ($\eta_t = 0.035$, $\delta_t = 0.013$). This is consistent with the Kanaya–Okayama range~\cite{Kanaya1972} of approximately $0.09\,\mu\text{m}$ at 3.5 keV and approximately $0.3\,\mu\text{m}$ at 7 keV for the present composition and density. Since transmission is negligible below 3.5 keV, we have $\sigma_{\mathrm{esc}} \simeq \delta_r + \eta_r$, which is 1.130, 1.462, 1.323, and 1.015 at 100, 250, 500, and 1000 eV, respectively [Fig.~\ref{fig:yields}(a)]. The film is therefore expected to charge positively at the sampled energies from 100~eV to 1~keV. At 1~keV, $\sigma_{\mathrm{esc}}>1$ even though $\delta_r<1$. { The calculated maximum secondary-electron yield,
$\delta_r^{\max}=1.212$, is comparable in magnitude
to the range $1.1$--$1.3$ reported for Fe~\cite{Seiler1983},
although the tabulated maximum for Fe occurs
at a higher primary energy of approximately
$400~\mathrm{eV}$. 
This comparison provides a qualitative plausibility check on the predicted emission scale, although the different composition and surface conditions preclude direct validation for Fe–Cr–Nb–Zr alloys, for which we are not aware of directly comparable measurements.}

\subsubsection{Dependence on the incidence angle}

The SEY increases with incidence angle [Fig.~\ref{fig:yields}(b)], reaching $\delta_r=1.307$ at $30^\circ$ and $1.572$ at $60^\circ$ for $E_0=250$ and 300 eV, respectively. At oblique incidence, the primaries deposit their energy closer to the surface, increasing the escape probability of the secondaries. When the primary penetration depth is much greater than the secondary-electron escape depth, only secondaries generated within a thin near-surface layer contribute significantly to the SEY. In this limit, the geometrical compression of the
primary trajectory along the surface normal at
oblique incidence leads to the secant law,
$\delta_r(\theta)=\delta_r(0)/\cos\theta$~\cite{Seiler1983}.
At high primary energies, our results closely follow
this scaling at $30^\circ$ and approach it progressively
at $60^\circ$.
For primary energies between 1 and 7~keV,
$\delta_r(30^\circ)/\delta_r(0^\circ)\approx1.15$,
compared with $1/\cos30^\circ=1.155$.
At $60^\circ$, the ratio increases from 1.69 at
$1~\mathrm{keV}$ to 1.88 at $7~\mathrm{keV}$,
approaching the secant-law prediction of 2.
At lower primary energies, the primary range becomes
comparable with the secondary-electron escape depth,
and the ratios fall below the secant-law prediction.

\subsubsection{Sensitivity to configurational disorder}
\label{sensitivity}

\begin{figure}[tbp]
\centering
\includegraphics[width=\columnwidth]{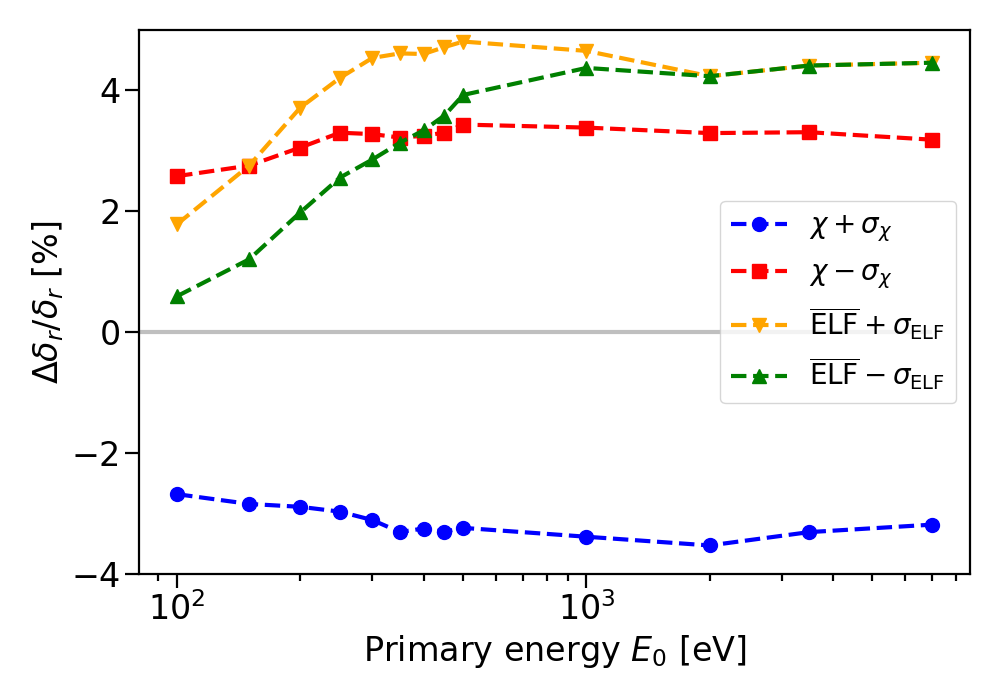}
\caption{Relative change in the reflected secondary-electron yield at normal incidence when the work function is varied by $\pm\sigma_\chi$ around $\bar\chi = 3.936\, \eV$ (blue and red dashed lines), or when the IMFP and DIIMFP are computed from $\ELF_{\pm}^{\mathrm{sens}}$ (yellow and green dashed lines), relative to the reference calculation in Fig.~\ref{fig:yields}(a). These calculations are performed with $U_0=\chi+\Delta_{\mathrm F}$.}
\label{fig:disorder}
\end{figure}

To quantify how disorder propagates to the observables, we repeated the normal-incidence simulations with $\chi=\bar\chi\pm\sigma_\chi$ (i.e. 3.806 and 4.066~eV) and, separately, with the IMFPs and DIIMFPs of $\ELF_{\pm}^{\mathrm{sens}}$. All these tests use $U_0=\chi+\Delta_{\mathrm F}$, with $\Delta_{\mathrm F}$ held fixed. The relative changes in $\delta_r$ are shown in Fig.~\ref{fig:disorder}. The work-function spread changes $\delta_r$ by about $\mp3\%$, almost uniformly with energy, consistently with the change in surface transmission of slow secondaries [Eq.~\eqref{eq:T}].\\
\indent
Both sensitivity spectra increase $\delta_r$, by 0.6--1.8\% at 100~eV and by up to 4.8\% above 300~eV. Their separate fitting and finite-momentum extension produce IMFP changes with different energy dependences. The lower envelope, $\ELF_{-}^{\mathrm{sens}}$, lengthens the IMFP by 7--10\% below 100~eV, but only by 4--5\% above 200~eV. The associated yield increase is consistent with a longer escape depth for slow secondaries outweighing reduced energy deposition by the primaries. Conversely, the upper envelope, $\ELF_{+}^{\mathrm{sens}}$, shortens the IMFP by only 1--4\% below 50~eV, but by 7--8\% above 200~eV. Here, increased near-surface energy deposition can outweigh the shorter secondary-electron escape depth. The effect of the ELF perturbations exceeds that of $\sigma_\chi$ above a few hundred eV, whereas the work function dominates at lower energies.\\
\indent
These tests quantify sensitivity to the prescribed optical perturbations and their separate parametrisation, together with the work-function variation. Within the present 16-atom bcc solid-solution model and the band-referenced prescription, the investigated changes in the ELF and work function alter the reflected SEY by less than $5\%$ when varied separately. This weak sensitivity supports the use of representative configurations for transport calculations within the sampled model.

\begin{figure}[tbp]
\centering
\includegraphics[width=\columnwidth]{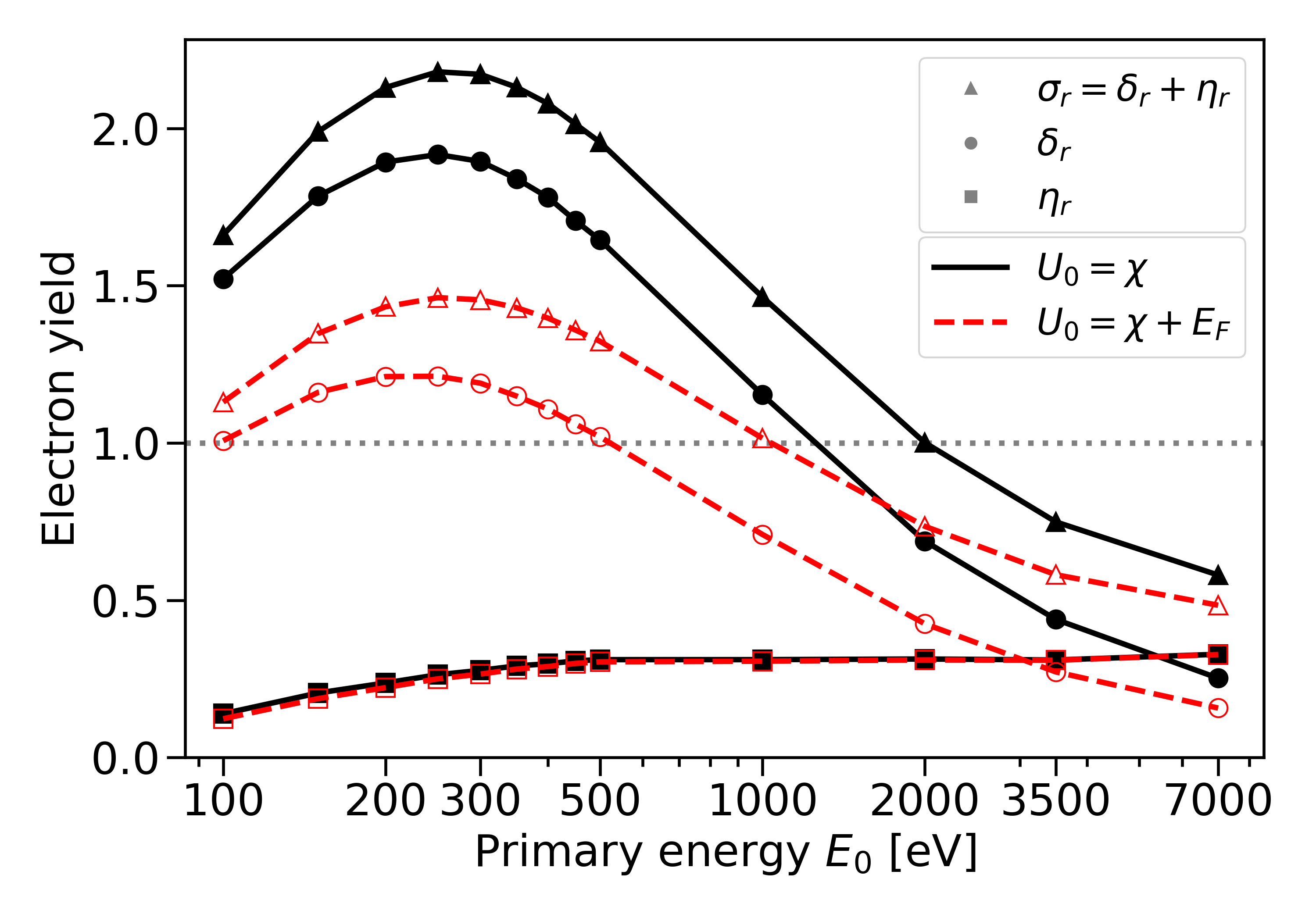}
\caption{Reflected secondary-electron yield $\delta_r$, backscattering coefficient $\eta_r$ and their sum $\sigma_r$ for the two effective prescriptions in Sec.~\ref{sec:mc}, using $\chi=3.936~\mathrm{eV}$ and transport inputs derived from $\overline{\ELF}$. For $U_0=\chi$ (black lines), $\delta_r$ is 1.5--1.6 times as large as for $U_0=\chi+\Delta_{\mathrm F}$ (red dashed lines), whereas $\eta_r$ is nearly unaffected above 250~eV. The offset labelled $E_\mathrm{F}$ in the legend corresponds to $\Delta_{\mathrm F}=6.59~\mathrm{eV}$ in the text.}
\label{fig:U0}
\end{figure}

{
\subsubsection{Dependence on the inner potential \texorpdfstring{$U_0$}{U0}}
\label{sec:U0}
{Figure~\ref{fig:U0} compares $\delta_r$, $\eta_r$ and $\sigma_r=\delta_r+\eta_r$ for the two prescriptions in Sec.~\ref{sec:mc}, $U_0=\chi$ (black lines) and $U_0=\chi+\Delta_{\mathrm F}$ (red dashed lines), using $\chi=3.936~\mathrm{eV}$ and transport inputs derived from $\overline{\ELF}$. With $U_0=\chi$, $\delta_r$ is 1.5--1.6 times as large as for $U_0=\chi+\Delta_{\mathrm F}$ at all sampled primary energies, and its maximum increases from 1.21 to 1.92. This difference has two origins. First, the $U_0=\chi$ prescription gives a larger transmission probability [Eq.~\eqref{eq:T}] and a wider escape cone. Second, the band-referenced prescription evaluates the transport tables at $K=\mathcal{E}+\Delta_{\mathrm F}$ rather than $K=\mathcal{E}$. This shortens the IMFP of slow secondaries by $17\%$ at $\mathcal{E}=30~\mathrm{eV}$ and $41\%$ at $\mathcal{E}=10~\mathrm{eV}$, reducing their escape depth. An additional simulation with $U_0=\chi+\Delta_{\mathrm F}$ but transport tables evaluated at $\mathcal{E}$ separates these effects: surface transmission and the shifted transport inputs reduce $\delta_r$ by factors of about 1.3 and 1.2, respectively. In contrast, $\eta_r$ changes by at most $5\%$ above 250~eV and by $13\%$ at 100~eV. The ratio of $\sigma_r$ between the two prescriptions therefore decreases from about 1.5 below 500~eV to 1.2 at 7~keV, where backscattering dominates the total yield. The implications are discussed further in Sec.~\ref{sec:approximations}.}
}

\subsubsection{Simulated energy-loss spectra}

\begin{figure}[tbp]
\centering
\begin{overpic}[width=0.98\columnwidth] {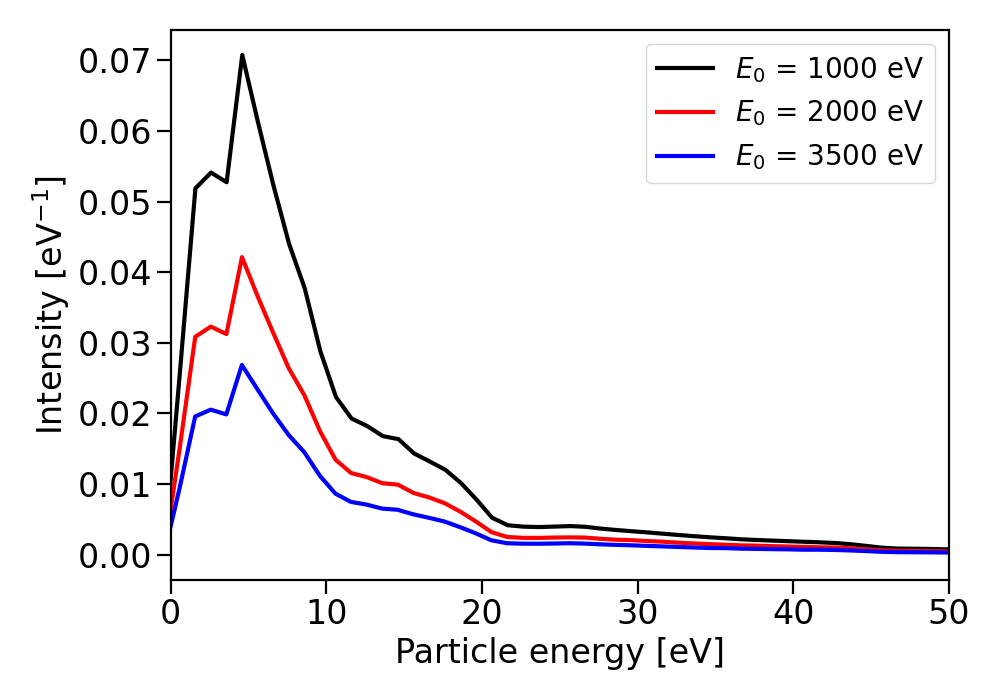}
  \put(5,69){\textbf{(a)}}
\end{overpic}
\begin{overpic}[width=0.98\columnwidth]{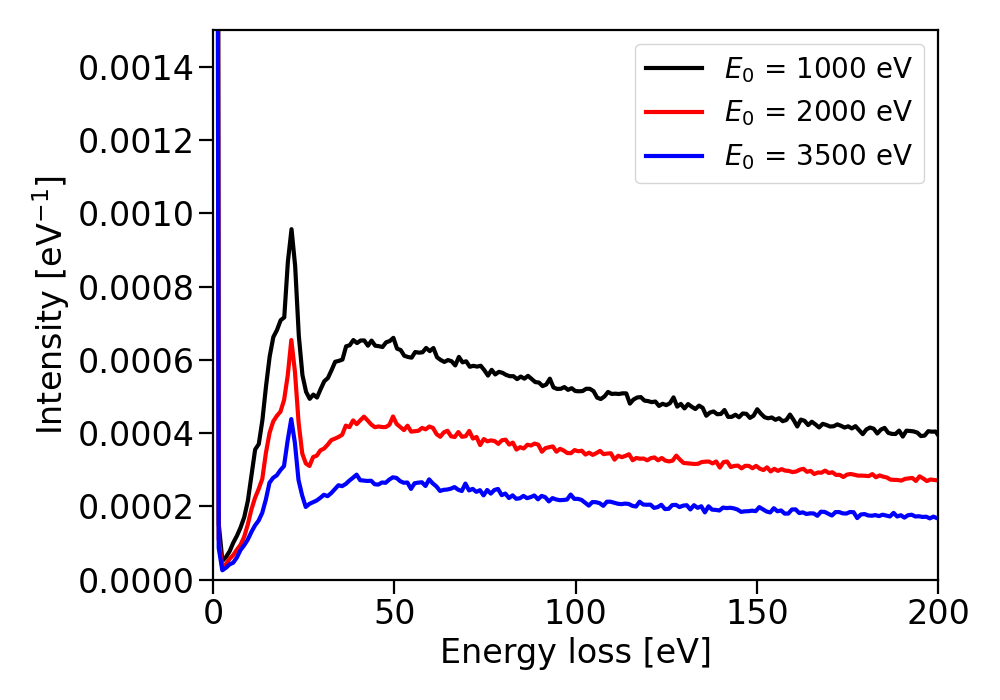}
  \put(5,69){\textbf{(b)}}
\end{overpic}
\caption{(a) Simulated spectra of low-energy reflected electrons in the secondary-electron region, with kinetic energies in vacuum below 50~eV, for Fe--Cr--Nb--Zr at normal incidence and primary energies of 1, 2, and 3.5~keV. (b) Simulated REELS spectra at normal incidence for primary energies of 1, 2, and 3.5 keV, including bulk inelastic losses. These calculations are performed with $U_0=\chi+\Delta_{\mathrm F}$.}
\label{fig:reels}
\end{figure}

Figure~\ref{fig:reels}(a) shows the energy distributions of low-energy reflected electrons, with the secondary-electron peak at a few eV clearly visible. Figure~\ref{fig:reels}(b) presents the simulated energy-loss spectra for $E_0 = 1$, 2, and 3.5~keV at normal incidence, showing the zero-loss (elastic) peak produced by primary electrons that are backscattered after one or more elastic collisions without energy loss.
At finite energy loss, the spectrum exhibits a prominent bulk-plasmon feature at $W\approx20~\mathrm{eV}$, together with additional structures associated with multiple inelastic scattering events. 
These spectra provide predictions for the bulk inelastic-loss contribution to REELS.
Since only the bulk ELF is used here, surface-plasmon losses, expected near
$\hbar\omega_p/\sqrt{2}\approx15~\mathrm{eV}$ in the free-electron limit, are not included. Quantitative comparison with experimental REELS spectra, particularly in the near-elastic region, would also require the inclusion of surface excitations~\cite{SalvatPujolWerner2013}.

\section{Approximations and outlook}
\label{sec:approximations}

These results should be interpreted in the context of the approximations introduced at the various stages of the workflow.\\
\indent
The simulated REELS spectra include bulk losses but omit surface excitations. These would be needed for a quantitative comparison with experiment, particularly near the elastic peak.\\
\indent A second surface-related approximation concerns electrons that escape through the surface barrier.
The refraction and transmission of electrons at the surface depend on the effective inner potential $U_0$, the step between the internal propagation potential and the vacuum level. As shown in Sec.~\ref{sec:U0}, the two tested prescriptions change $\delta_r$ by a factor of about 1.6 through both surface transmission and the kinetic-energy argument of the transport inputs. Both prescriptions simplify the multiband electronic structure and replace the surface potential by an abrupt step; their comparison quantifies model sensitivity without providing rigorous bounds. More accurate descriptions of the internal dispersion and a smooth surface barrier, with a consistent treatment of refraction and transmission, are possible extensions of the framework.\\
\indent
At the structural level, the bcc solid-solution model is not intended to predict the equilibrium microstructure of Fe--Cr--Nb--Zr, as discussed in Sec.~\ref{sec:sqs}. Competing phases, including possible Laves-phase precipitates, could alter the dielectric response and thus the resulting transport properties. Extending the present analysis to such competing structures would provide a useful test of whether the ELF and the associated transport observables can discriminate between different microscopic structural models.

The transport calculations neglect spin polarisation and SOC. For the representative configuration examined, both effects introduce only small changes in the optical ELF (Sec.~\ref{sec:spin_soc}).\\
\indent 
Elastic scattering is further treated as incoherent atomic scattering within the muffin-tin approximation. 
The finite-cluster calculations discussed in Appendix~\ref{app:coherent} do not yield a converged bulk EMFP and also differ from the muffin-tin treatment in their underlying atomic potentials.
We therefore retain incoherent elastic scattering in the current transport model. A consistent description of coherent multicentre scattering in an extended periodic solid would require a dedicated treatment of screening and remains an interesting direction for future work.\\
\indent 
The treatment of electron excitation also involves approximations that become progressively more relevant at large energy and momentum transfers. For $W<100$~eV, the excitation weight $H(B|W)$ is obtained from first-principles transition matrix elements in the optical limit. At and above this threshold, it is approximated from the occupied density of states, thereby assigning equal weight to all occupied states satisfying $B<W$. A more accurate approach would be based on shell-resolved generalised oscillator strengths, as used in the MELF-GOS method~\cite{Pedrielli2021}, together with explicit finite-$q$ corrections. At fixed electron energies between 0.5 and 10~keV, $8$--$17\%$ of inelastic events involve losses above $100~\mathrm{eV}$. These fractions do not determine the contribution of such events to the yield, since a single large energy transfer can initiate a secondary cascade.\\
\indent 
Finally, the present Monte Carlo description does not include phonon-assisted processes (polaronic trapping effects are expected to be negligible in this metallic alloy). Electron--phonon scattering is expected to be most relevant for the slowest secondary electrons and in the near-elastic region of REELS spectra. \\
\indent While our Monte Carlo scheme has been validated against measured electron-emission spectra and yields for elemental metals, including Cu, Ag, and Au~\cite{Azzolini2019,Azzolini2020,Taioli2023LISA}, a direct comparison with SEY and REELS measurements on Fe–Cr–Nb–Zr films is currently not available and would be the most natural next step in its validation. 

%% ======================================================================
\section{Conclusions}
\label{sec:conclusions}
%% ======================================================================

We have developed a first-principles-based workflow for energetic-electron transport in equiatomic Fe--Cr--Nb--Zr. It combines the ab initio dielectric response with NIST-derived high-energy core contributions, Dirac partial-wave elastic scattering, a binding-energy-resolved description of secondary-electron generation, and calculated work functions. Using eight relaxed 16-atom configurations obtained from a reference SQS by composition-preserving rearrangements, we quantified configurational variations in the ELF, IMFP and work function and assessed their influence on the reflected SEY through targeted MC sensitivity tests.\\
\indent
The bulk plasmon lies at $20.8~\mathrm{eV}$, and the ensemble-averaged IMFP has a minimum of $4.4~\text{\AA}$ near $100~\mathrm{eV}$. The plasmon peak height has a relative standard deviation of about $9\%$, compared with $1.1\%$ for the integrated optical spectral weight and $2.7$--$3.1\%$ for the IMFP between $50~\mathrm{eV}$ and $5~\mathrm{keV}$. The calculated (001) work function is $3.94\pm0.13~\mathrm{eV}$ (mean $\pm$ standard deviation across configurations). For $U_0=\chi+\Delta_{\mathrm F}$, separate MC sensitivity tests change the reflected SEY by about $\mp3\%$ when varying the work function by one standard deviation, and by up to $4.8\%$ when using the independently fitted and dispersed one-standard-deviation optical ELF envelopes, mainly above a few hundred eV. Each investigated perturbation changes the yield by less than $5\%$. Within the present model, the IMFP and reflected SEY are less sensitive to the sampled spectral variations than the height of the plasmon peak.\\
\indent
Between 1 and 10~keV, where the result is insensitive to the energy-loss integration cutoff, the calculated IMFPs are 15--16\% shorter than the TPP-2M predictions. At 100~eV, the difference is $8\%$ for $W_{\max}=E/2$ and about $30\%$ for the extended limit $W_{\max}=E$, as in the Penn-algorithm comparison~\cite{TPP2M1994}. Here, $E$ is the kinetic-energy argument of the tabulated scattering inputs. This model dependence exceeds the sampled configurational spread, while its relation to material-specific accuracy requires an independent experimental benchmark.\\
\indent
For the representative configuration tested, spin polarisation and the estimated SOC correction produce only minor changes in the optical ELF, suggesting a limited influence on the inelastic transport inputs within the structural model and energy range investigated.\\
\indent
A distinctive feature of the workflow is its binding-energy-resolved description of secondary-electron generation. For losses below $100~\mathrm{eV}$, the initial-state binding energy is sampled using first-principles transition matrix elements. Such losses account for $83$--$92\%$ of inelastic events at fixed electron energies between $0.5$ and $10~\mathrm{keV}$. Near-threshold semi-core excitations can dominate the excitation probability just above their binding energies, producing slow secondaries that often cannot overcome the surface barrier, a feature that a mean binding-energy approximation cannot capture.\\
\indent
With $U_0=\chi+\Delta_{\mathrm F}$ and $\Delta_{\mathrm F}=6.59~\mathrm{eV}$, the SEY exceeds unity between about 100 and 500~eV and reaches a maximum of 1.21 at 250~eV; with $U_0=\chi$, the maximum rises to 1.92. The backscattering coefficient approaches 0.33 at a few keV for both prescriptions, and the high-energy angular dependence of the SEY approaches the secant law. The sensitivity of the absolute SEY to the choice of internal kinetic energy and surface barrier is substantially larger than its sensitivity to the sampled configurational variations.\\
\indent
These results concern energetic-electron transport and complement the established role of disorder scattering in suppressing near-Fermi electrical and thermal transport, which has been linked to slow energy dissipation and radiation tolerance in concentrated alloys~\cite{Zhang2015}. For the sampled bcc configurations, disorder redistributes optical spectral weight more strongly than it changes the IMFP and electron yields. Within this 16-atom ensemble, the results support the use of representative configurations to construct energetic-electron transport inputs. They do not establish the response of competing phases or determine the radiation tolerance of Fe--Cr--Nb--Zr, which also requires energy transfer to the lattice and defect evolution.\\
\indent
For the band-referenced prescription, the predicted emission scale of clean Fe--Cr--Nb--Zr surfaces is comparable to values typical of clean metals~\cite{Seiler1983}. Under the electron-irradiation conditions considered here, an initially uncharged, electrically floating film would tend to charge positively at primary energies of a few hundred eV and negatively at higher energies. Applications involving spacecraft surfaces, test masses of space-borne gravitational-wave detectors~\cite{Taioli2023LISA}, and accelerator vacuum chambers require an assessment of surface preparation, contamination and oxidation. For example, thermal activation of TiZrV non-evaporable getter coatings reduces their maximum SEY from above 2 to below 1.1~\cite{Henrist2001}. Displacement damage by ions and neutrons, central to the structural response of nuclear materials~\cite{Pickering2021}, lies beyond the scope of the present electron-transport model.\\
\indent
No input was fitted to measured electron yields. The predicted SEY and bulk-loss contribution to REELS therefore provide quantitative targets for future measurements on Fe--Cr--Nb--Zr films. Their absolute values retain the model uncertainty quantified by the two tested prescriptions, particularly for slow secondary electrons, while the investigated optical and work-function perturbations produce comparatively modest changes.

\section*{Data availability}

Data supporting the findings of this article are available from the authors upon reasonable request.

\section*{Acknowledgements}

The authors thank Prof. Montoncello (Department of Physics, University of Ferrara) for granting access to computational resources. 
This paper and related research have been conducted during and with the support of the Italian National PhD Programme in Space Science and Technology.

%% ======================================================================
\appendix
%% ======================================================================

\section{Equation of state and convergence tests}
\label{app:convergence}

\begin{figure}[tbp]
\centering

\begin{overpic}[width=0.95\columnwidth]{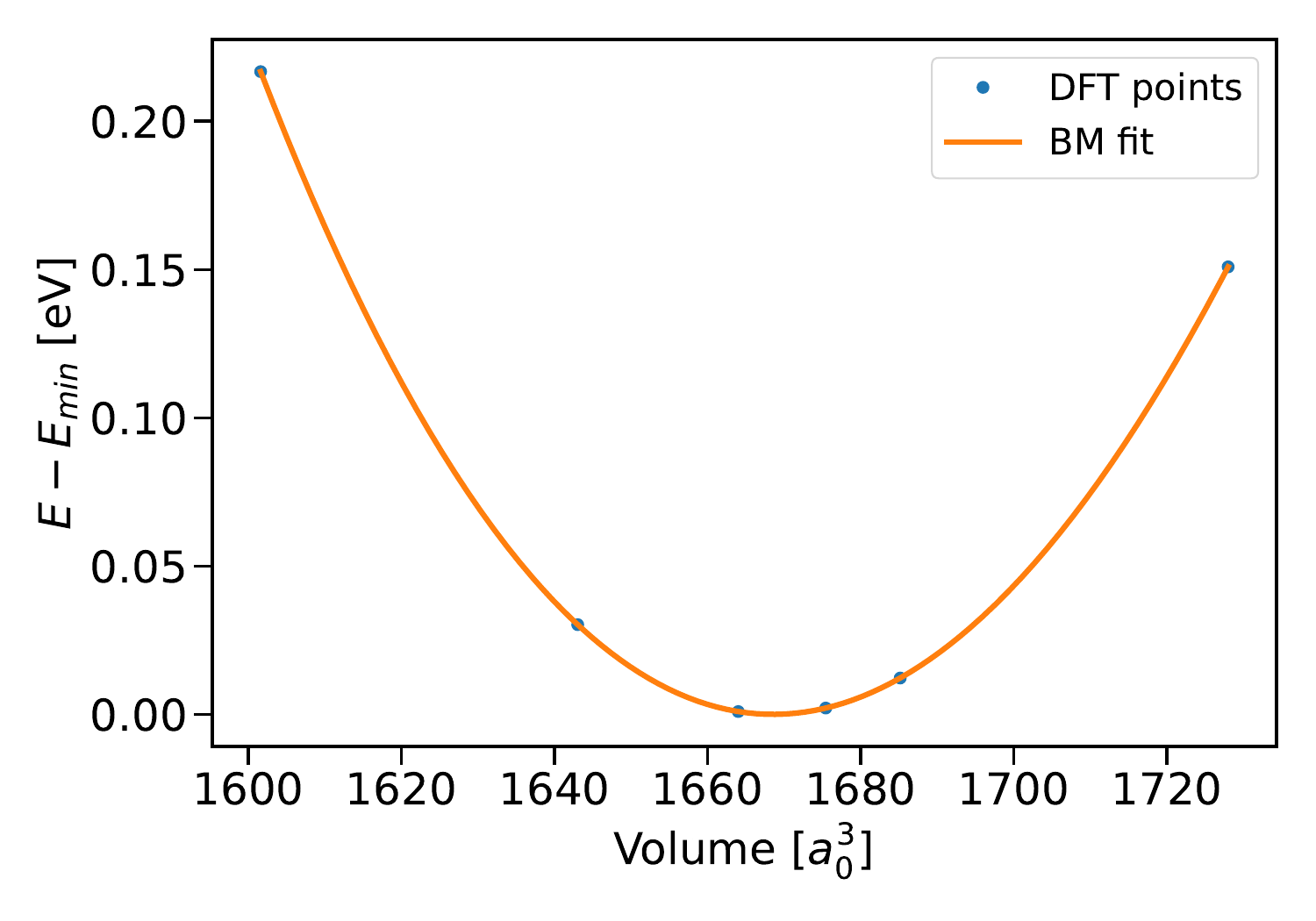}
  \put(3,68){\small\bfseries (a)}
\end{overpic}
\par\vspace{2pt}

\begin{overpic}[width=0.95\columnwidth]
              {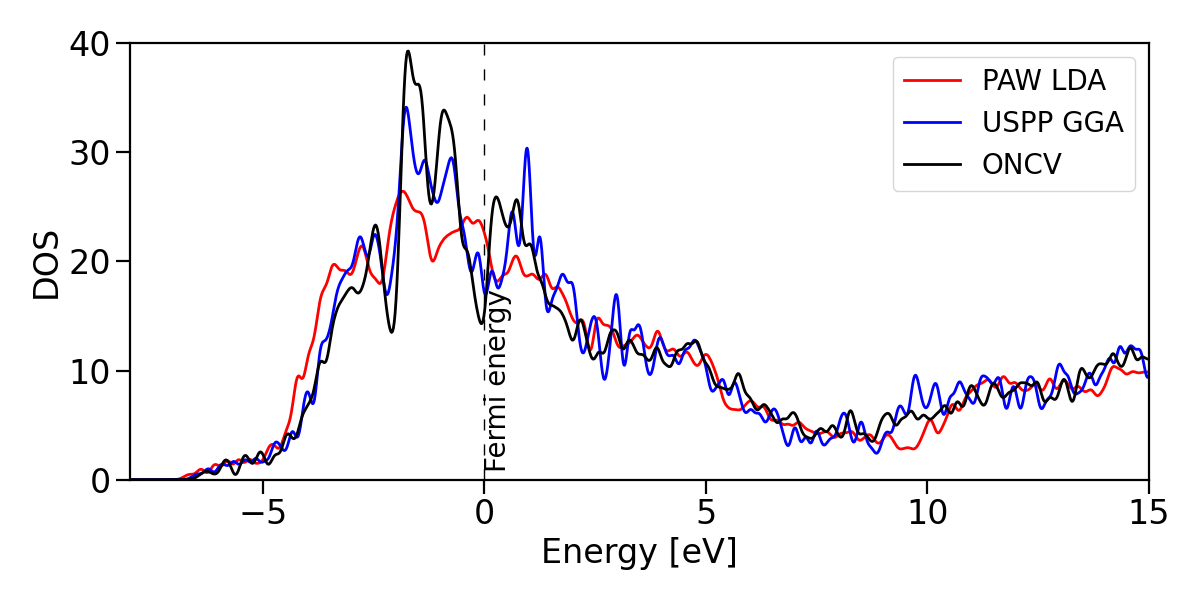}
  \put(3,54){\small\bfseries (b)}
\end{overpic}

\caption{(a) Energy as a function of volume
for the 16-atom SQS and Birch--Murnaghan fit
(ONCV-PBE).
(b) DOS near $E_\text{F}$ for the three
pseudopotential/functional combinations
in Table~\ref{tab:dft}.}
\label{fig:app_eos}
\end{figure}

Figure~\ref{fig:app_eos}(a) shows the Birch–Murnaghan fit to the energies of the relaxed SQS at several volumes (ONCV-PBE). The resulting lattice parameters for the three pseudopotential sets are listed in Table~\ref{tab:dft}. 

\begin{figure}[tbp!]
\centering

\begin{overpic}[width=0.9\columnwidth]
              {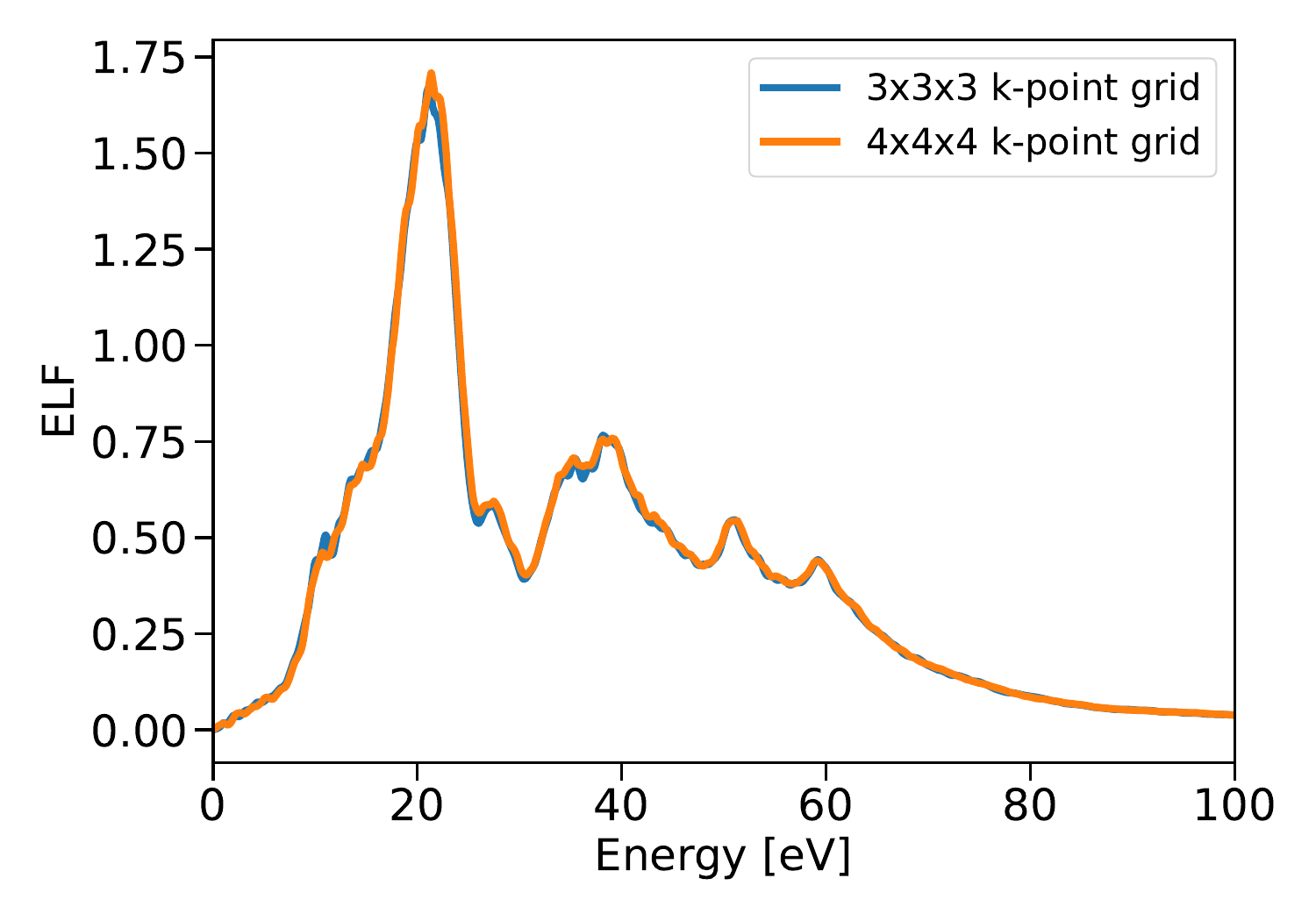}
  \put(1,70){\small\bfseries (a)}
\end{overpic}
\par\vspace{2pt}

\begin{overpic}[width=0.9\columnwidth]
              {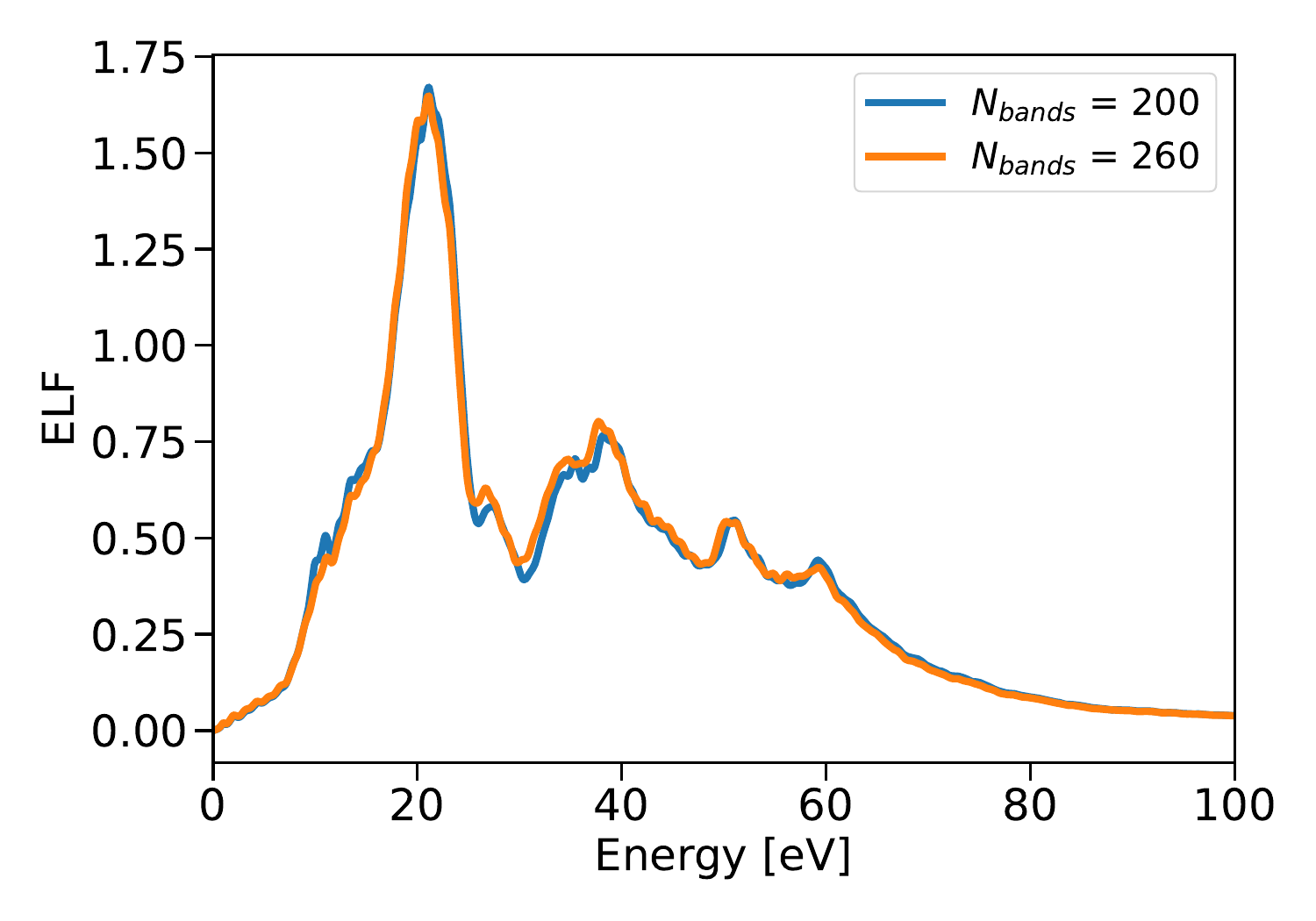}
  \put(1,70){\small\bfseries (b)}
\end{overpic}

\caption{Convergence of the optical ELF with respect
to (a) the $\mathbf{k}$-point grid and
(b) the number of bands.}
\label{fig:app_conv}
\end{figure}

Figure~\ref{fig:app_eos}(b) compares the corresponding DOS near $E_\text{F}$: all predict metallic behaviour with similar broad features.

Figure~\ref{fig:app_conv} shows the convergence of the optical ELF with respect to the $\mathbf{k}$-point grid and the number of bands. Increasing the grid from $3\times3\times3$ to $4\times4\times4$, and the number of bands from 200 to 260, leaves the ELF essentially unchanged.

\section{Coherent elastic scattering}
\label{app:coherent}

To assess interference between the scattering amplitudes of different atoms, which is neglected in Eq.~\eqref{eq:descs}, we used the \textsc{ELSCATM} code of the \textsc{ELSEPA} package~\cite{Salvat2005}.

\begin{figure}[tbp!]
\centering
\includegraphics[width=0.9\columnwidth]{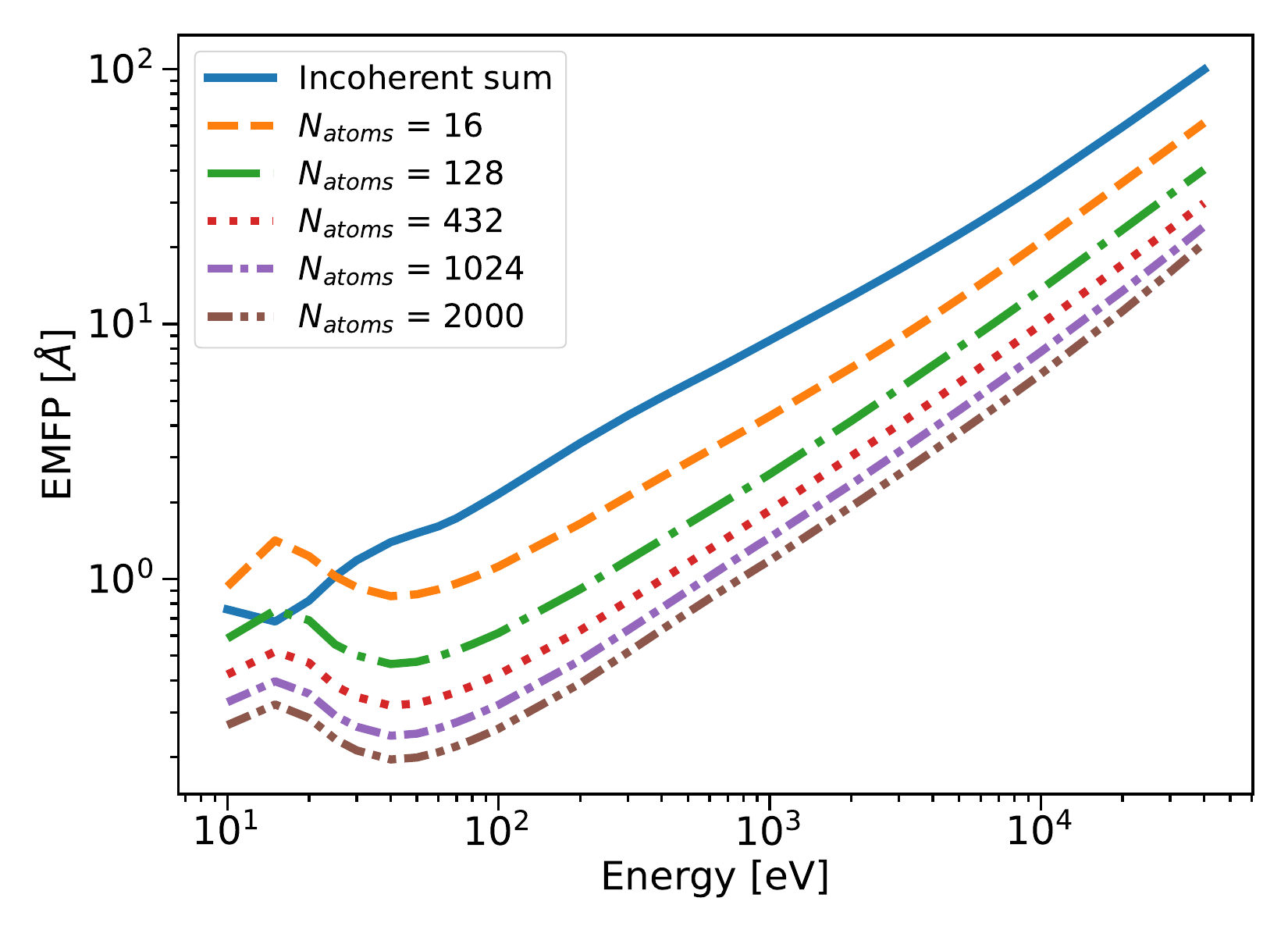}
\caption{Elastic mean free paths from the incoherent muffin-tin sum (\textsc{ELSCATA}) and from coherent \textsc{ELSCATM} calculations for clusters of 16 to 2,000 atoms.}
\label{fig:app_coherent}
\end{figure}
This programme coherently sums the atomic amplitudes for a given molecular geometry, and we applied it to finite clusters obtained by repeating the SQS from $1\times1\times1$ (16 atoms) to $5\times5\times5$ (2000 atoms). The original limit on the number of atoms in \textsc{ELSCATM} was removed for this purpose. Since molecular polarisability is not defined for such clusters, polarisation and absorption were omitted. The resulting EMFPs (Fig.~\ref{fig:app_coherent}) differ substantially from the incoherent result at all energies, showing a qualitatively different energy dependence below $\sim\!50\eV$. Even for the 16-atom cluster, the EMFP is about half the incoherent value above 50 eV. This difference cannot be attributed to interference alone because \textsc{ELSCATM} uses free-atom potentials without muffin-tin truncation. More importantly, the EMFP decreases monotonically with cluster size, without any sign of convergence: at 1~keV it drops from 4.4~\AA\ for 16 atoms to 1.2~\AA\ for 2000 atoms, compared with 8.6~\AA\ in the incoherent muffin-tin model. 
The lack of convergence across the investigated cluster sizes shows that these finite-cluster calculations do not provide a stable bulk EMFP estimate. We therefore retain the incoherent muffin-tin treatment for the present MC simulations and leave a consistent treatment of coherent multicentre scattering in periodic solids for future work.

\FloatBarrier

\end{document}